\pdfoutput=1
\documentclass[pdflatex,sn-apa]{sn-jnl}

\usepackage{graphicx}%
\usepackage{multirow}%
\usepackage{amsmath,amssymb,amsfonts}%
\usepackage{amsthm}%
\usepackage{mathrsfs}%
\usepackage[title]{appendix}%
\usepackage{xcolor}%
\usepackage{textcomp}%
\usepackage{manyfoot}%
\usepackage{booktabs}%
\usepackage{array}%

\newcolumntype{L}[1]{>{\raggedright\arraybackslash}p{\dimexpr#1\linewidth-2\tabcolsep\relax}}
\newcolumntype{R}[1]{>{\raggedleft\arraybackslash}p{\dimexpr#1\linewidth-2\tabcolsep\relax}}

\newcommand{\tblrowsep}{\addlinespace[5pt]}

\makeatletter\NAT@longnamesfalse\makeatother

\AtBeginDocument{}

\begin{document}

\title[Decentralized in design, concentrated in operation]{Decentralized in design, concentrated in operation: Why a blockchain-based data marketplace did not become a sustained market}

\author*[1]{\fnm{Teruaki} \sur{Hayashi}}\email{teruaki.hayashi@r.hit-u.ac.jp}

\author[2]{\fnm{Takumi} \sur{Shimizu}}\email{takumis@sfc.keio.ac.jp}

\author[3]{\fnm{Hiroyasu} \sur{Matsushima}}\email{matsushima-h@staff.kanazawa-u.ac.jp}

\affil*[1]{\orgname{Hitotsubashi University}, \orgaddress{\country{Japan}}}

\affil[2]{\orgname{Keio University}, \orgaddress{\country{Japan}}}

\affil[3]{\orgname{Kanazawa University}, \orgaddress{\country{Japan}}}

\abstract{Multilateral data marketplaces were expected to underpin the data economy, yet many have stayed thin or closed. Blockchain-based designs promise a different outcome: a thick market without a central intermediary, data as a tradable asset, lasting relationships among participants, and records and governance independent of any operator. Ocean Protocol, a representative implementation of this design, nevertheless saw paid trading end within two years of launch. We ask why a decentralized data marketplace did not become a sustained market. To answer, we test the four promises, so far untested in operation, against the complete on-chain records of Ocean Protocol's Polygon deployment over 47 months (4,413 orders). None of the promises held. Paid trading arose almost entirely during a reward program run by the protocol's foundation and all but ceased once its rule was tightened against wash trading. Tokens representing access rights were mostly consumed in the transaction that acquired them rather than held or resold, and participants who traded for payment did not stay. The availability of assets and the survival of the ecosystem depended on off-chain services and decision rights, each held by a single entity. The marketplace did not become a sustained market because its promises failed, not in the decentralized base layer, which worked as designed, but in the layers above it, where single entities set the conditions. Decentralization should therefore be assessed by asking which layer depends on whom.}

\maketitle

\section{Introduction}\label{sec:1}

For more than a decade, data marketplaces that match many sellers with many buyers have been expected to play a central role in the data economy by enabling companies to share and trade data \citep{abbas2021,schomm2013}. Yet multilateral data marketplaces have struggled to achieve market thickness, that is, a sufficient pool of sellers and buyers willing to trade with one another, and many have failed \citep{koutroumpis2020,spiekermann2019}. Most of the marketplaces covered by early surveys have since disappeared \citep{kennedy2022}. Blockchain was expected to enable marketplaces without intermediaries and decentralized platforms \citep{kollmann2020,lage2022}, and it has since been applied to data marketplaces. A decentralized data marketplace represents access rights to data as tokens, called datatokens; executes pricing, payment, and access control through smart contracts; and records every transaction on a public ledger \citep{mcconaghy2022}. Drawing on the potential that \citet{alt2020b} attributes to blockchain markets and on the aims that \citet{mcconaghy2022} states for this design, we summarize its promises in four points: (1) an open, thick multilateral market without a central intermediary; (2) data as an asset that can be held, transferred, and resold; (3) direct and continuing trading relationships among participants; and (4) permanence and decentralized governance, in which records and assets do not depend on the will of an operator and participants hold decision rights.

Ocean Protocol is a representative implementation of this design and a recurring case in research on decentralized data marketplaces. It nevertheless did not become a sustained market: paid trading ended within two years of launch, and use had all but ceased by 2026. A decentralized design did not spare it from the path that multilateral data marketplaces have repeatedly followed \citep{kennedy2022,spiekermann2019}. We ask why.

Prior research gives only partial answers. It explains why centralized data marketplaces remain thin \citep{koutroumpis2020,spiekermann2019}, shows that new intermediaries emerge in blockchain applications despite the promise of disintermediation \citep{feulner2025}, and reports tensions between decentralized ideals and operational reality in data ecosystems \citep{kernstock2025,moller2025}. Research on decentralized data marketplaces themselves concentrates on design proposals and typologies \citep{christidis2022,lage2022,tonnissen2020}. What remains open is whether the promises of the design hold once such a marketplace operates.

Our main question is: Why did a decentralized data marketplace not become a sustained market? We answer it by asking, for each of the four promises in turn, whether it held in operation.

RQ1: How did paid trading emerge and end, and how much of it reflected real demand?

RQ2: Were datatokens used as assets, as the design intended, and what determined their use?

RQ3: Did participants stay and form continuing trading relationships?

RQ4: On whom, and in which layer, did the availability of assets and the survival of the ecosystem depend?

Two of these questions cannot be answered from general arguments about decentralized markets. First, how a tokenized access right is actually used (RQ2) cannot be derived from arguments about tokenization in general \citep{catalini2020,sockin2023}; it depends on features specific to data as a good and has to be observed. Second, whether assets and the ecosystem are independent of an operator (RQ4) cannot be judged for the market as a whole, because decentralization differs from layer to layer \citep{ovezik2025}. A blockchain-based market consists of a base layer that records transactions; an application layer through which participants access the market; an operational layer of off-chain services that deliver the data and hold the keys to asset metadata, that is, the descriptions of what each asset contains; and a decision-rights layer that determines the future of the protocol. If one layer is decentralized and another is concentrated, the availability and survival of the ecosystem depend on the concentrated layer. The question is therefore not whether the market is decentralized but which layer depends on whom.

To answer these questions, we follow one deployment of such a marketplace, Ocean Protocol on the Polygon network, from the launch of its contracts until trading and use had all but ceased. Its complete on-chain records show, transaction by transaction and without reliance on self-reports, who registered, acquired, and used which data and when. They also cover three decisions of the foundation behind the protocol: a change to the rule of its reward program in 2023, the merger of its token into that of an alliance of projects in 2024, and its withdrawal from the alliance in 2025. From the sequence and structure of the observed changes, we build an explanation of the outcome.

This study makes three contributions, which follow the research questions. First, to research on data marketplaces (RQ1 and RQ3), it shows with transaction records from launch to decline that removing the intermediary does not by itself make a market thick: volume can be created by rewards and conceal thinness, and those who trade for payment need not stay. Second, to research on tokenization (RQ2), it shows that issuing an access right as a token does not make it an asset; how the token is used depends on the nature of the good and on the marketplace that presents it. Third, to research on the governance of platforms and data ecosystems (RQ4), it replaces the binary question of whether a market is decentralized with a layer-by-layer description of who controls what, and it extends case-study findings on re-intermediation \citep{feulner2025} and on the tension between decentralized ideals and operational reality \citep{kernstock2025} to an explanation based on longitudinal transaction data. Methodologically, it offers procedures that rely on neither indexes nor self-reports: recovering metadata that remain encrypted on-chain and tracing participants across a token merger.

Section~\ref{sec:2} presents the theoretical background and derives the research questions, Section~\ref{sec:3} the data and methods, Section~\ref{sec:4} the results for each research question, Section~\ref{sec:5} the discussion and limitations, and Section~\ref{sec:6} the conclusion.

\section{Theoretical background}\label{sec:2}

\subsection{Data marketplaces: Why multilateral markets remain thin}\label{sec:2.1}

Data marketplaces have been surveyed since the early 2010s. Early surveys classified web-based data marketplaces along dimensions such as type, pricing model, and data access \citep{schomm2013,stahl2016}. \citet{azcoitia2022} listed 180 data trading entities and studied 97 of them in depth, distinguishing general-purpose marketplaces from niche marketplaces that target specific industries. \citet{kennedy2022} found that buyers and sellers spend most of their effort on one-on-one price negotiation and noted that the marketplaces analyzed in the early surveys have largely disappeared. Multilateral data marketplaces depend on attracting a critical mass of buyers and sellers, yet data are still rarely traded through them, and they are seldom commercially viable \citep{abbas2021,bergman2022,spiekermann2019}. Of more than 210,000 data products listed on commercial marketplaces, most were free or had no fixed price, and only about 4,200 carried a price \citep{azcoitia2023}.

Explanations point to the nature of data as a good and to the institutions of the market. Data are nonrival and replicable; their quality and usefulness are hard to verify before a transaction, and their subsequent use and redistribution cannot easily be traced. An intermediary that collects and sells information can gain market power, which can make the use and transfer of information inefficient \citep{bergemann2019}. These properties keep potential participants away: buyers will not pay for data whose quality they cannot assess, and sellers hold back data whose later use they cannot control and avoid depending on an intermediary with market power. Markets must also be designed to work: a marketplace has to provide thickness by attracting a sufficient proportion of potential participants, overcome the congestion that thickness brings, and make participation safe \citep{roth2009}. Applying this framework to markets for data, \citet{koutroumpis2020} described an efficient market as one that offers both thickness and safety, the latter meaning that participants cannot misrepresent information. They argued that multilateral data marketplaces struggle to achieve thickness because data quality is difficult to assess without rigorous provenance. We call a market that does not attract enough sellers and buyers to achieve thickness a thin market.

Studies of data sharing among firms list a lack of trust in appropriate data usage, fear of losing control, uncertainty about the value of data, and the difficulty of establishing suitable partnerships as barriers \citep{fassnacht2023}. These problems are sharper in data marketplaces because participants have no prior relationship \citep{agahari2022}, and they bear on whether sellers and buyers stay in a market. In addition, the value of data cannot be fully disclosed before purchase, there are no ownership rights in data, and access and use are governed by licenses \citep{schomm2013,spiekermann2019}. What is traded is therefore a right to use. If that right is not held, transferred, and exercised as intended, the market lacks a good to trade.

\subsection{Blockchain-based markets: Re-intermediation and the measurement of decentralization}\label{sec:2.2}

Blockchain-based markets were expected to bypass intermediaries and reduce the cost of mediating between buyers and sellers \citep{alt2020b} and to correct the imbalance of value distribution between marketplace operators and users \citep{kollmann2020}. Economic analyses argue that blockchain lowers the cost of bootstrapping and operating a marketplace without assigning control to a centralized intermediary, thereby reducing the market power of intermediaries \citep{catalini2020}. Tokenization can act as a commitment device: by delegating control to its users, a platform commits not to exploit them. The cost is that no owner with an equity stake remains who, as in a conventional platform, would subsidize participation to build network effects \citep{sockin2023}. Research on re-intermediation, however, shows that new intermediaries emerge. From two cases, \citet{feulner2025} identified the drivers that create new intermediary roles and observed that critical functions can become recentralized in a small set of expert actors even when a system is technically decentralized. \citet{bendig2025} concluded that the opportunities of blockchain for multi-sided platforms do not follow automatically from using blockchain features but depend on how the features are applied. Empirical studies of Web3 applications also document dependence on centralized off-chain components: the assets of about a quarter of the Ethereum non-fungible token (NFT) contracts examined were no longer accessible, NFTs can be hijacked through users' interactions with centralized entities, and most clients reach the blockchain through servers run by a small number of companies \citep{franceschet2023,stoger2023,wang2023}.

Methods for measuring decentralization have also been systematized. The Nakamoto coefficient is the minimum number of entities that would have to be compromised to control a subsystem \citep{srinivasan2017}. Studies using this and related metrics show that decentralization must be measured separately for each layer or facet of a system, that it differs across layers, and that conclusions depend on the choice of metric \citep{ovezik2025}. For NFT markets, studies of trade networks \citep{nadini2021} and of wash trading \citep{vonwachter2023} offer measurement methods based on on-chain records; the latter detects wash trading from closed cycles of transactions and presents its result as a lower bound.

\subsection{Decentralized data marketplaces and data ecosystems: Design ideals and operational reality}\label{sec:2.3}

In a centralized marketplace, the operator performs every market function, from discovery and settlement to delivery and the setting of rules. A decentralized data marketplace moves these functions to a public ledger and to the participants \citep{mcconaghy2022}, with the aim of removing the need to trust and pay an intermediary, making the transfer of rights traceable, and keeping the market alive if the operator withdraws.

Research on decentralized data marketplaces concentrates on design proposals and typologies: marketplace designs for IoT data \citep{christidis2022}, a taxonomy of token-based business models \citep{tonnissen2020}, and types of decentralized platform business models \citep{lage2022}. The survey by \citet{azcoitia2022} includes entities that use blockchain, such as Streamr and Ocean Protocol, and reports that most of the surveyed entities were scaling their customer base or were in commercial development. Insights on blockchain and electronic commerce have been described as ``still anecdotal and lacking a common understanding of key concepts'' \citep{madlberger2025}.

Prior work on Ocean Protocol has described its design \citep{mcconaghy2022}, proposed applications \citep{meneguzzo2023}, and critically reviewed its decentralization \citep{mafrur2025}. \citet{bergman2022} assigned it to the facilitating archetype, an independently owned, market-oriented marketplace that only facilitates buying and selling.

Research on data ecosystems and data spaces, by contrast, studies decentralized designs in operation \citep{moller2024}. \citet{kernstock2025} reported a tension between the aspiration for decentralized governance and the need for centralized orchestration: as ecosystems mature, they move toward a more centralized operational reality, and central governance roles are often needed to cope with growing complexity \citep[see also][]{moller2025}. \citet{ammann2025} showed that decentralizing infrastructure and governance enhances value creation but constrains value capture and that, in the marketplace type, publishers of data (providers, in their terms) either sell or donate it. Organizations that see no means of appropriating value often refrain from sharing data in the first place \citep{nienstedt2025}.

\subsection{Research gap and analytical framework}\label{sec:2.4}

These literatures answer parts of our question. What is missing is evidence from operation over time. Work on decentralized data marketplaces concentrates on designs and typologies, the ecosystem studies rest on interviews at a single point in time and call for longitudinal research \citep{ammann2025,kernstock2025}, and no study has followed such a marketplace at the transaction level from launch to decline. Whether the promises of the design hold in operation therefore remains untested.

We therefore test the four promises one by one (Table~\ref{tab:1}). For each promise, research on centralized marketplaces names the reason for failure that the design is meant to remove, and the corresponding research question asks whether it was removed in operation. For an open and thick market without an intermediary, the reason is the shortage of sellers and buyers and the cost of intermediation (RQ1). For data as an asset, it is the absence of ownership rights in data, which leaves only access to be traded (RQ2). For direct and continuing trading relationships, it is the exit of publishers that cannot capture value (RQ3). For permanence and decentralized governance, it is dependence on an operator that can withdraw or change the rules unilaterally (RQ4). We observe the answers in records rather than in accounts of them: transactions show what participants did, and the contracts, the reward distributions, and the off-chain services show who set the conditions under which they did it.

RQ4 requires a description of who performs each function and who can change it. Platform research shows that owners govern through boundary resources and the allocation of decision rights and that platforms differ in ownership and in the autonomy of complementors \citep{ghazawneh2013,hein2020,parker2016,tiwana2014}. In a blockchain-based market, ownership is divided among a foundation, a decentralized autonomous organization, and token holders, so these instruments sit in different places. Following the practice of measuring decentralization layer by layer \citep{ovezik2025}, we group the functions of the marketplace by where they are performed and by who can change them. Contract and settlement, the object of exchange, pricing, and record keeping are executed by smart contracts on the public ledger (the base layer). Participants reach these contracts and discover assets through marketplaces (the application layer). Indexing and delivery are performed by off-chain services: an index and a delivery service, called the Provider in Ocean Protocol, which also holds the key that decrypts the metadata (the operational layer). Rule setting, which covers the reward rules, the parameters of the contracts, and the future of the token, lies with those who hold decision rights (the decision-rights layer). Participants are not a layer but the actors who use each layer. The layers are our instrument for RQ4; for RQ1 to RQ3, they let us name who set the conditions that the transactions reflect.

\begin{table}[!htbp]
\caption{Analytical framework: research questions, the promises they test, the reasons for failure that the promises address, and indicators.}\label{tab:1}
\begin{tabular}{@{}L{0.070}L{0.320}L{0.250}L{0.360}@{}}
\toprule
RQ & Promise of the decentralized design & Reason for failure identified for centralized marketplaces & Main indicators \\
\midrule
RQ1 & An open, thick multilateral market without a central intermediary. Smart contracts execute payment and settlement, and anyone can run a marketplace & Too few sellers and buyers for the market to achieve thickness. Finding counterparties and verifying data quality are difficult. The intermediary collects fees, and value distribution favors the operator & Monthly number of transactions and amount paid. Share of fees in the amount paid. Concentration among sellers and buyers. Share of the amount paid that matches wash-trading patterns. Rewards distributed and their recipients \\
\tblrowsep
RQ2 & Data as an asset. Access rights are issued as tokens that can be held, transferred, and resold & There are no ownership rights in data, so only access can be traded, and resale is prohibited by contract. Prices are hard to establish & Share of orders consumed at acquisition. Holding time between acquisition and consumption. Number of re-uses and Compute-to-Data orders. Days from publication to first use. Supply and balances of datatokens \\
\tblrowsep
RQ3 & Direct and continuing trading relationships among participants. Publishers set their own prices and deal with consumers without an operator in between & Publishers (providers) exit and the market disappears. Those that see no way to capture value refrain from sharing & Structure of the paid and free networks and share of participants active in both. Transitions of participants among the paid, free-only, and inactive states. Share of participants who left \\
\tblrowsep
RQ4 & Permanence and decentralized governance. Records are kept on a public ledger, anyone can run an index or a delivery service (Provider), and rule setting is divided among a foundation, a decentralized autonomous organization, and token holders & The market disappears when the operator withdraws. The operator sets the rules unilaterally & Concentration of marketplaces, templates, and Provider operators. Share of assets whose metadata were obtained or recovered, and dependence on Providers. Owners and administrative events of the contracts. Orders and participants before and after the token merger and the withdrawal, and whether they moved to the destination chain \\
\botrule
\end{tabular}
\end{table}

\section{Methodology}\label{sec:3}

\subsection{Research setting: Ocean Protocol and the observation period}\label{sec:3.1}

\begin{figure}[!htbp]
\centering
\includegraphics[width=1\linewidth]{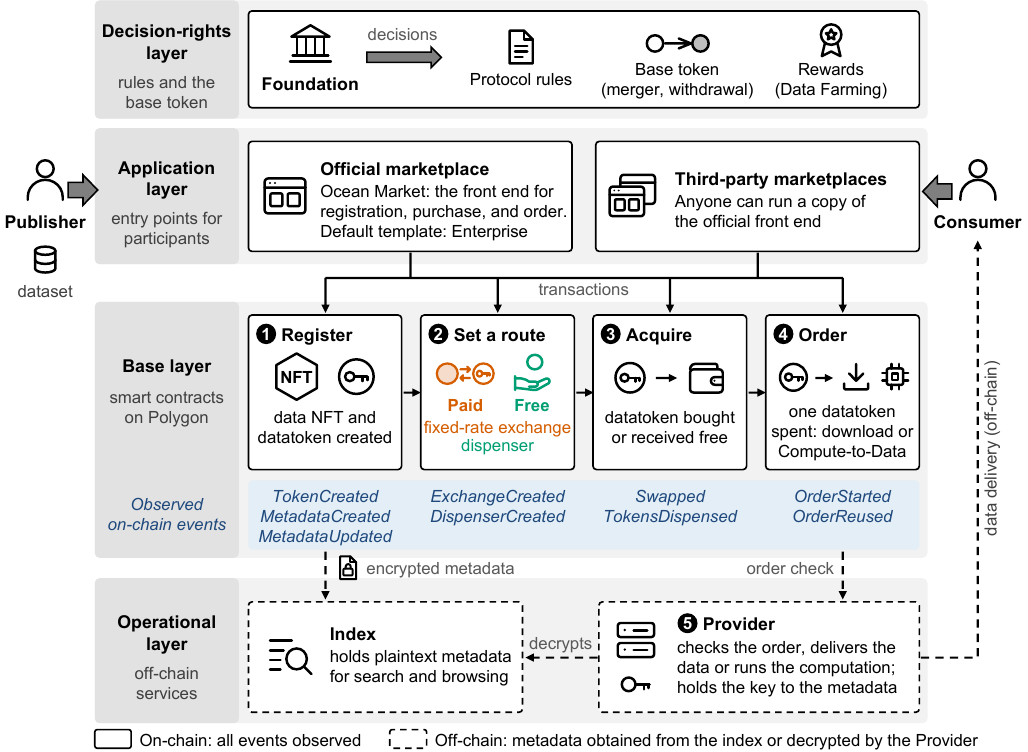}
\caption{Components of Ocean Protocol and the points observed in this study. Numbers 1 to 5 mark the path from the publication of an asset to its use. Blue text indicates events that can be observed on-chain, and dashed lines indicate off-chain components.}\label{fig:1}
\end{figure}

Figure~\ref{fig:1} shows the components of Ocean Protocol along the path from the publication of an asset to its use. When a publisher registers a dataset as an asset, two tokens are created: an ERC-721 token that represents the asset (data NFT) and an ERC-20 token that represents the right to use its services (datatoken). Each datatoken follows one of two templates, which is recorded at its creation. The Standard template adds an order function to the basic ERC-20 functions, whereas the Enterprise template also provides a function that acquires a datatoken and places an order in a single transaction, so that the datatoken is consumed on the spot. Unless publishers interact with the contracts directly, they receive the default template of the front end, that is, the marketplace site through which they register the asset. The official marketplace, Ocean Market, uses Enterprise as its default.

The publisher then chooses a paid or a free route. On the paid route, the publisher sets a price at the fixed-rate exchange, and buyers exchange a base token for the datatoken at that price. The base token is mainly mOCEAN, which is the OCEAN token bridged from Ethereum to Polygon at a one-to-one rate. On the free route, the publisher sets up a dispenser, from which consumers receive datatokens at no cost. A consumer spends one datatoken to place an order, which requests either a download or Compute-to-Data, in which the consumer's algorithm runs on the data without the data being released to the consumer. The order is served by the Provider, an off-chain service that delivers the data, runs Compute-to-Data, and holds the key that decrypts the asset metadata \citep{oceanprotocol2025a}. A publisher can run its own Provider or use the official one run by the foundation.

This explanatory single-case study \citep{yin2018} examines the deployment of version 4 of Ocean Protocol on Polygon. Of the five production networks that the protocol supported in March 2023 (Ethereum, Polygon, BNB Smart Chain, Energy Web Chain, and Moonriver; \citealp{oceanprotocol2023c}), Polygon holds 97.5\% of the datatokens (2,321 of 2,380 as of November 28, 2026; Appendix Table~\ref{tab:A2}), and the official marketplace operated on it. The other deployments are examined only for the reappearance of its participants (Section~\ref{sec:4.4}). The observation period is the 47 months from May 2022, when the contracts were deployed, to April 2026 (Appendix~\ref{app:A.1}).

Within this period, the foundation behind the protocol changed the conditions of the ecosystem three times. We treat these changes as reference events and compare activity before and after them: the first bears on RQ1, the second and third on RQ4. First, it tightened the rule of Data Farming, a program that paid weekly rewards in OCEAN to holders of locked OCEAN according to the consume volume (the amount paid for use) of the assets to which they allocated it. During the 20 weekly rounds of the Beta phase (October 27, 2022 to March 15, 2023), the cap on rewards was lowered step by step; from the Main phase (March 16, 2023), it was 0.1\% of consume volume, the rate of the protocol fee, a level chosen so that creating volume to earn rewards would no longer pay (Ocean Protocol, 2023a, 2023c; Appendix~\ref{app:C.2}). Second, the OCEAN token was merged into the token of the Artificial Superintelligence Alliance (FET); the merger was announced in March 2024, and conversion started on July 1, 2024 \citep{oceanprotocol2024a}. Third, the foundation announced its withdrawal from the alliance on October 9, 2025 \citep{oceanprotocol2025b}.

\subsection{Data}\label{sec:3.2}

The primary data are all events emitted by Ocean-related contracts on Polygon during the observation period. We identified the contracts from Ocean's official address list and collected the events from the blockchain logs: 2,312 registrations of datatokens, 2,372 purchases, 1,816 free acquisitions, 4,413 orders, and 203 re-uses (Appendix Table~\ref{tab:A1}; the consistency checks are in Appendix~\ref{app:A.2} and the sources in Appendix~\ref{app:A.6}).

The population comprises all 2,312 datatokens registered on Polygon during the period and the 2,286 data NFTs to which they belong; the 1,365 data NFTs for which no datatoken was created cannot be acquired or ordered and are not included (Appendix~\ref{app:A.5}). We define it by on-chain registrations rather than by the official index because the index excludes retired assets and assets whose Provider no longer responds, which would remove every asset that left the market.

The official index returned metadata for only 449 of the 2,286 assets (19.6\%). Asset metadata (name, description, license, and service definitions) are recorded on-chain in a form encrypted with the Provider's key, and the plaintext used for search and browsing is held by an off-chain index. We therefore asked the Provider that had encrypted the on-chain metadata of each asset to decrypt them, queried successor nodes when the original Provider did not respond, and checked every recovered document against the hash recorded on-chain (Appendix~\ref{app:B}). Each asset falls into one of four classes (Table~\ref{tab:2}). Recovery raised the number of assets with metadata to 1,329 (58.1\%) and the share of orders that refer to an asset with metadata from 25.7\% to 88.1\%. Analyses that use metadata are limited to these 1,329 assets (Appendix~\ref{app:B.3}); Section~\ref{sec:4.4} examines the assets that could not be recovered.

\begin{table}[!htbp]
\caption{Classes of metadata retrieval.}\label{tab:2}
\begin{tabular}{@{}L{0.170}R{0.080}R{0.080}L{0.670}@{}}
\toprule
Class & n & \% & Description \\
\midrule
Indexed & 449 & 19.6 & Metadata obtained from the official index \\
\tblrowsep
Recovered & 880 & 38.5 & Encrypted metadata recorded on-chain were decrypted by the Provider and matched against the on-chain hash \\
\tblrowsep
Unrecoverable & 479 & 21.0 & Encrypted metadata are recorded on-chain but cannot be decrypted (Appendix Table~\ref{tab:B1}) \\
\tblrowsep
None & 478 & 20.9 & No metadata were recorded on-chain; publication was not completed \\
\botrule
\end{tabular}
\end{table}

\subsection{Preprocessing and measures}\label{sec:3.3}

\subsubsection{Participants}\label{sec:3.3.1}

The unit of analysis for participants is the blockchain address, and we treat one address as one actor. We define four roles from the events: the holder, who receives the revenue of an asset; the payer, who pays for an order; the consumer, who is granted the right to use and may differ from the payer; and the marketplace operator, identified by the fee address recorded in each order (15 addresses, which we treat as 15 marketplaces).

Records that name a contract rather than a participant are resolved to the participant behind the contract, and the 126 abandoned assets, whose rights were sent to a burn address (an address whose private key no one holds), are merged into one synthetic node (Appendix~\ref{app:A.3}). Appendix Table~\ref{tab:C8} reconciles the counts of participants across the analyses.

\subsubsection{Amounts and prices}\label{sec:3.3.2}

Each purchase records how the amount paid is split among the holder, the protocol fee, and the fees of the marketplaces involved. The realized price is the amount paid divided by the number of datatokens received. Amounts are aggregated in mOCEAN, which accounts for 97.6\% of purchases, and are not converted to fiat currency, because conversion would confound changes in the crypto market with changes in this market.

\subsubsection{Use of datatokens (RQ2)}\label{sec:3.3.3}

Whether datatokens were held as assets or consumed immediately can be inferred from the form of each order. We classify orders into four types: an order in the same transaction as a purchase; an order in the same transaction as a free acquisition; a standalone order, which consumes a datatoken already held; and an order from a smart contract wallet (ERC-4337). For standalone orders, the holding time is the time from the payer's most recent acquisition of the datatoken to the order. The service type of an order (download or compute) is taken from the service definitions in the metadata. For each asset, we compute the days from registration to the first purchase. Transfers of datatokens between addresses are not among the collected events and are assessed from the supply and balances of the datatoken contracts (Appendix~\ref{app:C.10}).

\subsubsection{Participant network and change over time (RQ3)}\label{sec:3.3.4}

We build a directed graph with participants as nodes and token flows as edges: payments from buyers to holders (weighted by amount), fees from buyers to marketplaces, free distribution from holders to recipients, and orders from payers to holders. To determine whether paid exchange and free distribution involved the same participants, we analyze a paid network (payments and fees) and a free network (free distribution) separately, in addition to the combined network. For each, we report the connected components, the share of the largest component, and the overlap of participants between the paid and free networks (density and modularity are reported in Appendix Table~\ref{tab:C5}).

Participants are followed by half-year, because only 1.7\% of the gaps between a participant's activities exceed 180 days (Appendix~\ref{app:C.4}). Retention is measured in three ways. First, each participant is classified in each half-year as paid (a party to a paid transaction), free-only, or inactive, and we count the transitions between states in consecutive half-years. Second, we measure the time from each participant's first to last activity. Third, we compute the share of trading pairs in each quarter that are observed for the first time (Appendix~\ref{app:C.4}).

\subsubsection{Concentration and decentralization (RQ1, RQ4)}\label{sec:3.3.5}

The concentration of orders and of the amount paid across assets, sellers, and buyers is measured with the Gini coefficient and top shares. For sellers and buyers, the population is the participants with at least one transaction; for assets, it is all registered assets, including those without transactions.

Among the metrics proposed for decentralization \citep{ovezik2025}, we use the Nakamoto coefficient \citep{srinivasan2017}. With the shares of the entities in a subsystem sorted in descending order, $s_{1} \ge s_{2} \ge \dots$, the Nakamoto coefficient for a threshold $\theta$ is

\begin{equation}
N_{\theta} = \min\left\{ k : \sum_{i=1}^{k} s_{i} \ge \theta \right\},
\label{eq:1}
\end{equation}

\noindent that is, the smallest number of entities whose cumulative share reaches $\theta$. A smaller value means that fewer entities can dominate the subsystem. We use $\theta = 0.51$ and also report $\theta = 0.33$.

We compute the coefficient over the whole period for ten subsystems in three groups: six groups of participants, assets, and the layers distinguished in Section~\ref{sec:2} (marketplaces and templates in the application layer, and Provider operators in the operational layer). For the decision-rights layer, we read the owners of the contracts and their administrative events (Appendix~\ref{app:C.12}).

\subsubsection{Detection of wash trading (RQ1)}\label{sec:3.3.6}

Because Data Farming paid rewards according to consume volume, part of the amount paid may come from wash trading, that is, trades made to create a record of volume and earn rewards rather than to obtain data. Wash trading is known to inflate reported volume on crypto exchanges \citep{cong2023}. Intent cannot be observed, so we approximate it by patterns in the form of trades, following the detection of closed cycles among addresses in NFT markets \citep{vonwachter2023}. The thresholds in days and counts are our own; the shares reported below change little when they are varied (Appendix~\ref{app:C.9}). We apply four patterns to the 2,315 purchases in mOCEAN for which the holder is identified: (i) self-payment, in which the buyer and the holder are the same address; (ii) round trip, in which a purchase from A to B is matched by a purchase from B to A within 7 days; (iii) three-party cycle, in which A pays B, B pays C, and C pays A within the same 30-day window; and (iv) repeated purchase, in which the same buyer purchases the same asset five or more times. A purchase that matches any of (i) to (iii) meets the strict criterion, and the broad criterion adds (iv). We also report the amount paid by phase of Data Farming and on the last day of each weekly round (Section~\ref{sec:3.1}). We compare it with the rewards distributed on Ethereum (Appendix~\ref{app:C.13}). Appendix~\ref{app:A.4} gives the formal definitions.

These patterns are defined by form alone. They can include legitimate mutual purchases among participants who both publish and buy, and they miss trades that one actor makes across several addresses. We therefore do not treat the detected amount as the exact amount of wash trading. We treat purchases that meet the strict criterion as indistinguishable from wash trading and interpret the revenue based on real demand, $R_{\mathrm{real}}$, as bounded from above:

\begin{equation}
R_{\mathrm{real}} \le V - V_{\mathrm{strict}}, \qquad V = \sum_{p} v_{p}, \qquad V_{\mathrm{strict}} = \sum_{p \in W_{\mathrm{strict}}} v_{p}
\label{eq:2}
\end{equation}

\noindent where $v_{p}$ is the amount paid in purchase $p$, $V$ is the total amount paid, and $W_{\mathrm{strict}}$ is the set of purchases that meet the strict criterion. We also report the concentration of sellers after removing these purchases.

\subsubsection{Activity and participants after the merger (RQ4)}\label{sec:3.3.7}

To determine whether activity disappeared or moved to the infrastructure of the alliance after the merger, we examine both activity and participants. For activity, we scanned about 1.1 million smart contract executions on the Fetch.ai (ASI) chain, extracted those that refer to Ocean-related contracts, and counted as data trading only those that combine an operation equivalent to a purchase, a payment beyond fees, and a description indicating data trading.

For participants, we traced the 749 externally owned addresses (addresses controlled by a private key rather than by a smart contract) that appear in the collected events in any role. For each address, we checked whether an account derived from the same public key is active on the Fetch.ai chain, whether it converted OCEAN to FET through the official contract, and, if not, whether it still holds the token (Appendix~\ref{app:C.5}). We also checked whether these addresses appear as publishers or acquirers on three other networks on which Ocean contracts are deployed (Optimism, Ethereum, and Base; Appendix~\ref{app:A.5}).

\section{Results}\label{sec:4}

\subsection{Market thickness and real demand (RQ1)}\label{sec:4.1}

Paid trading did not reach the thickness needed to continue. Almost all of the amount paid fell within the 20 weekly rounds of the Beta phase of Data Farming, about half of it cannot be distinguished from wash trading, and revenue went to a few sellers, although fees were only 0.1\%.

\begin{figure}[!htbp]
\centering
\includegraphics[width=1\linewidth]{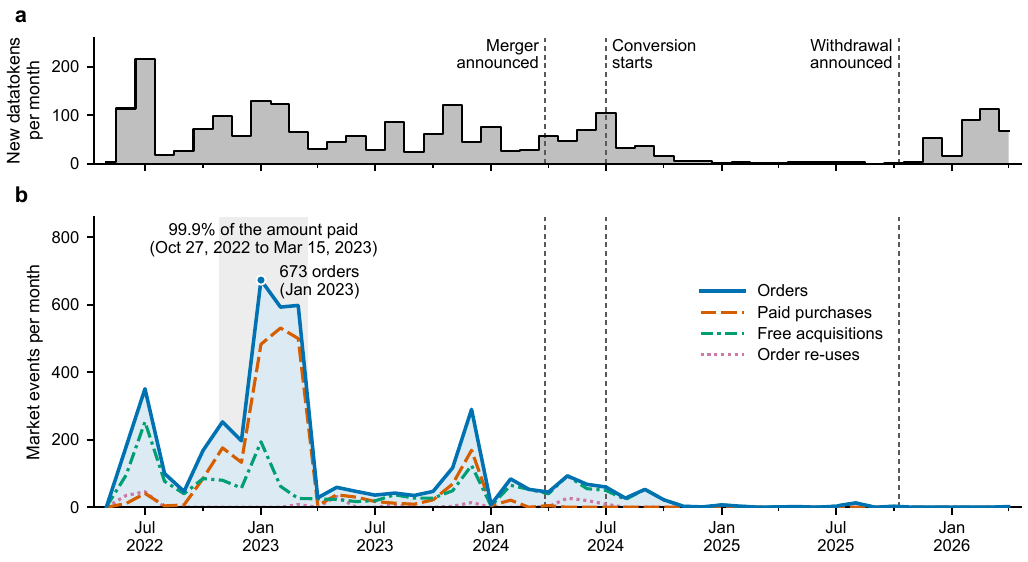}
\caption{(a) Monthly registrations of datatokens and (b) monthly market events (May 2022 to April 2026). The shaded band marks the Beta phase of Data Farming, and vertical dashed lines mark the announcement of the token merger, the start of conversion from OCEAN to FET, and the announcement of withdrawal from the alliance (dates in Section~\ref{sec:3.1}).}\label{fig:2}
\end{figure}

Paid trading existed only while volume was rewarded (Fig.~\ref{fig:2}b). Of the 42.0 million mOCEAN paid, 99.9\% fell within the Beta phase, 96.1\% of it on the last day of a round (Appendix Table~\ref{tab:C2} and Fig.~\ref{fig:C1}). The last round of the phase recorded 3.47 million mOCEAN; the first round of the Main phase recorded one purchase of 15 mOCEAN. The rewards distributed across all networks for these 20 rounds were 13 times the protocol fees paid on the purchases on Polygon (Appendix~\ref{app:C.13}). Free acquisitions and orders continued until April 2026, so that after a short period of paid trading the market consisted only of free distribution and use. Registrations continued as well (Fig.~\ref{fig:2}a), but none of the 301 assets registered in 2026 was acquired or ordered.

About half of this volume cannot be distinguished from wash trading (Table~\ref{tab:3}). Purchases that meet the strict criterion account for 50.2\% of the amount paid and those that meet the broad criterion for 79.5\%; revenue based on real demand is therefore at most 49.8\%. This bound is likely to be loose. Apart from self-payments, the amount that meets the strict criterion comes almost entirely from one group of 71 participants that traded only with one another, on the last days of the final 12 rounds of the Beta phase, and did not appear again. Most of the remaining volume passed between about ten buyers and ten sellers of another group, of 142 participants, also on the last days of rounds; for 59.7\% of this group's volume, the seller had allocated its own stake to the asset sold and thus earned rewards on the sale (Section~\ref{sec:4.3}; Appendix~\ref{app:C.13} and~\ref{app:C.14}).

What trading there was depended on few sellers and assets, although intermediation cost almost nothing: holders received 99.9\% of the amount paid, and the protocol fee was 0.1\%. Only 422 assets (18.3\% of those registered) had a paid purchase, and the top 10 of the 161 sellers received 61.6\% of the revenue (Appendix Table~\ref{tab:C1}). When the purchases that meet the strict criterion are removed, this share rises to 81.7\% (Table~\ref{tab:3}): removing wash trading strengthens concentration rather than weakening it. Judging from their names and descriptions, the assets purchased in the Beta phase mostly describe crypto markets, public statistics, and the reward program itself (Appendix Table~\ref{tab:C7}).

\begin{table}[!htbp]
\caption{Purchases, amount paid, and share by wash-trading pattern, and seller concentration after removal.}\label{tab:3}
\begin{tabular}{@{}L{0.250}R{0.130}R{0.170}R{0.130}R{0.160}R{0.160}@{}}
\toprule
Pattern & Purchases & Amount paid (mOCEAN) & Share of amount paid & Seller Gini after removal & Top-10 share after removal \\
\midrule
(i) Self-payment & 305 & 5,232,566 & 12.5\% & 0.849 & 57.5\% \\
\tblrowsep
(ii) Round trip (within 7 days) & 642 & 16,459,399 & 39.2\% & --- & --- \\
\tblrowsep
(iii) Three-party cycle (30-day window) & 521 & 15,575,445 & 37.1\% & --- & --- \\
\tblrowsep
(iv) Repeated purchase (5 or more) & 977 & 19,006,518 & 45.3\% & --- & --- \\
\tblrowsep
Strict criterion (i)--(iii) & 847 & 21,102,030 & 50.2\% & 0.896 & 81.7\% \\
\tblrowsep
Broad criterion (i)--(iv) & 1,488 & 33,368,984 & 79.5\% & 0.816 & 61.0\% \\
\tblrowsep
All paid purchases (reference) & 2,315 & 41,994,706 & 100\% & 0.867 & 61.6\% \\
\botrule
\end{tabular}
\end{table}

\subsection{Datatokens as the object of exchange (RQ2)}\label{sec:4.2}

Datatokens were used not as assets, as the design intended, but as access vouchers consumed at the moment of acquisition. This use followed the default template of the official marketplace, not the choices of individual consumers.

\begin{figure}[!htbp]
\centering
\includegraphics[width=1\linewidth]{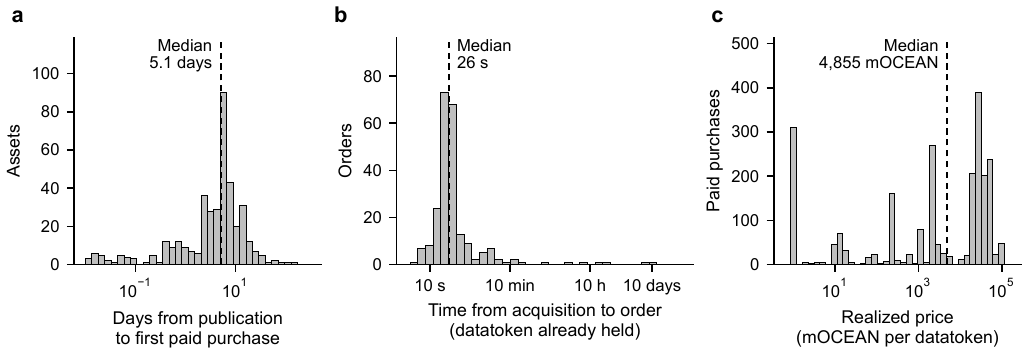}
\caption{(a) Days from publication to the first paid purchase (by asset, $n = 422$), (b) time from acquisition to order by the same payer (orders with a datatoken already held, $n = 230$), and (c) realized price of paid purchases (mOCEAN per datatoken, by purchase, $n = 2{,}315$). All horizontal axes are logarithmic.}\label{fig:3}
\end{figure}

Of all orders, 86.0\% acquired and consumed the datatoken in a single transaction (Table~\ref{tab:4}), and so did 78.4\% of the orders placed outside the Beta phase (Appendix~\ref{app:C.6}). Another 11.3\% consumed a datatoken that was already held, but held only briefly: for the 230 of these orders whose earlier acquisition by the same payer could be identified, the median time from acquisition to order was about 26 seconds (Fig.~\ref{fig:3}b). Nor were datatokens resold. One datatoken was sold back to the exchange, and no datatoken that was acquired and left unordered had moved from its acquirer by November 2026 (Appendix~\ref{app:C.10}).

Whether a datatoken was consumed at acquisition depended on its template. Orders placed at acquisition made up 93.1\% of the orders for assets published with the Enterprise template and none of those for assets published with the Standard template (Table~\ref{tab:4}). Enterprise, the default of the official marketplace (Section~\ref{sec:3.1}), accounted for 92.4\% of orders. The template in turn followed the channel of registration: 92.9\% of the datatokens registered through the official marketplace used Enterprise, as did all those registered through Acentrik, a third-party data marketplace platform developed by an automotive manufacturer \citep{polygonlabs2022}, against 29.5\% of the others (Appendix~\ref{app:C.11}).

The timing, type, and price of use point in the same direction. Use was limited to the period just after publication: 97.9\% of the 422 assets with a paid purchase received the first one within 30 days of publication (Fig.~\ref{fig:3}a; Appendix Table~\ref{tab:C6}). Re-use and computation were rare: downloads make up 91.6\% of the orders whose service type could be determined, and a single payer placed 87.2\% of the 266 Compute-to-Data orders (Appendix~\ref{app:C.3}). Prices carried little information about value: each publisher set them for each asset, and the median realized price was 23,095 mOCEAN in the Beta phase and 1.0 mOCEAN outside it (Fig.~\ref{fig:3}c). These patterns hold when the purchases that meet the strict criterion, or all purchases of the Beta phase, are removed (Appendix Table~\ref{tab:C6}).

\begin{table}[!htbp]
\caption{Types of orders and indicators of use by template. Percentages in parentheses are shares of the total.}\label{tab:4}
\begin{tabular}{@{}L{0.487}R{0.198}R{0.168}R{0.147}@{}}
\toprule
Indicator & All & Enterprise & Standard \\
\midrule
Registered assets & 2,312 & 1,553 (67.2\%) & 759 (32.8\%) \\
\tblrowsep
Orders & 4,413 & 4,077 (92.4\%) & 336 (7.6\%) \\
\tblrowsep
Share of sales in mOCEAN & 100\% & 99.8\% & 0.2\% \\
\tblrowsep
Median realized price (mOCEAN) & About 4,855 & 17,842 & 1.0 \\
\tblrowsep
Orders placed at acquisition (types (i) and (ii)) & 86.0\% & 93.1\% & 0\% \\
\tblrowsep
(i) Order with a purchase & 2,230 (50.5\%) & --- & --- \\
\tblrowsep
(ii) Order with a free acquisition & 1,565 (35.5\%) & --- & --- \\
\tblrowsep
(iii) Standalone order with a datatoken already held & 497 (11.3\%) & --- & --- \\
\tblrowsep
(iv) Order from a smart contract wallet & 121 (2.7\%) & --- & --- \\
\tblrowsep
Median time from acquisition to order (type (iii), $n = 230$) & About 26 seconds & --- & --- \\
\botrule
\end{tabular}
\end{table}

\subsection{Ties and retention of participants (RQ3)}\label{sec:4.3}

The market did not connect publishers and consumers in continuing trading relationships. Paid exchange and free distribution involved different participants, and those who traded for payment did not stay.

\begin{figure}[!htbp]
\centering
\includegraphics[width=1\linewidth]{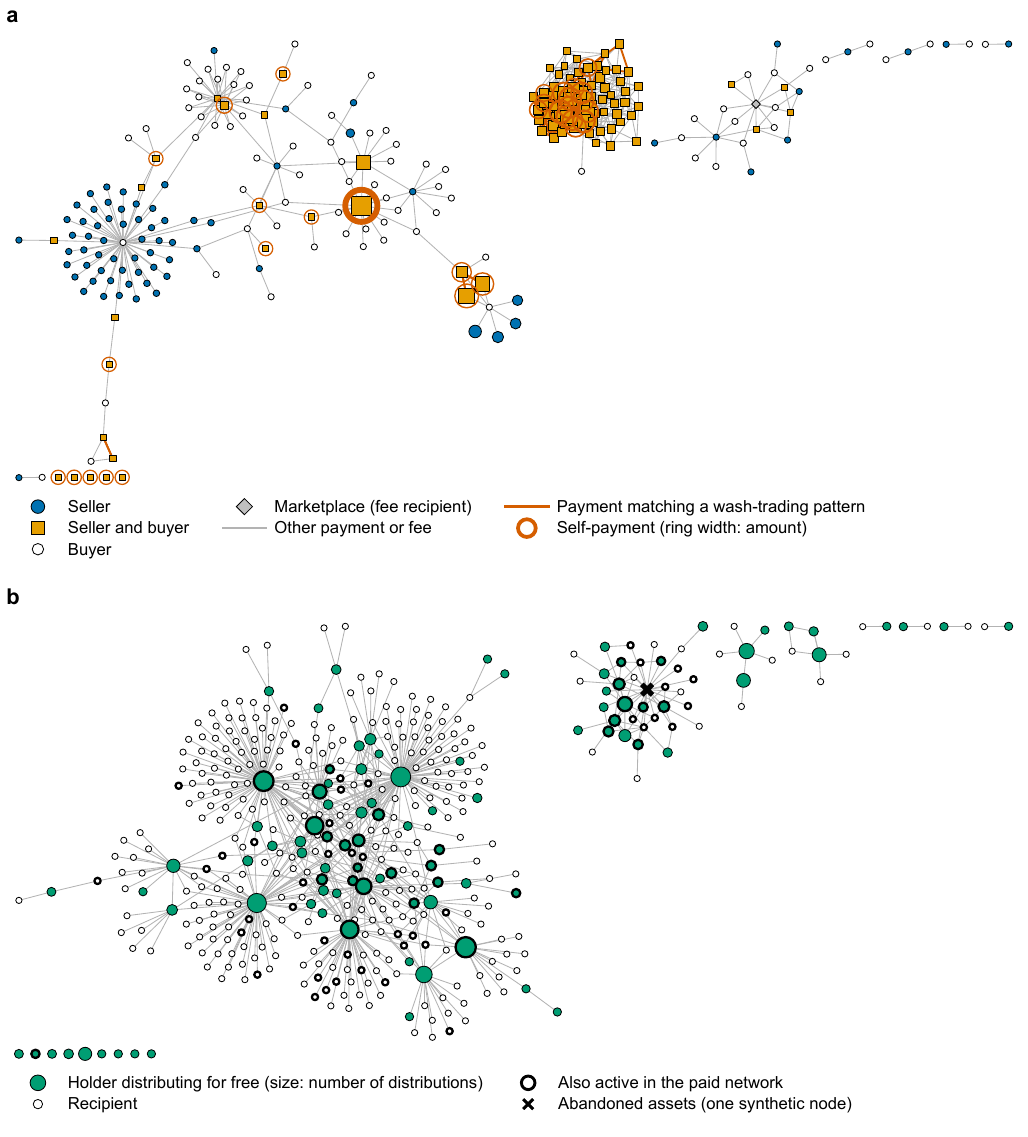}
\caption{(a) Paid network (payments from buyers to holders and marketplace fees) and (b) free network (free distribution from holders to recipients). (a) Thick lines are payments that match a wash-trading pattern (round trip or three-party cycle), rings are self-payments (ring width shows the amount), and symbol size shows the amount received. (b) Symbol size shows the number of free distributions, a thick outline marks the 73 participants who were also active in the paid network, and the cross is a synthetic node that represents abandoned assets.}\label{fig:4}
\end{figure}

Paid exchange and free distribution formed two networks with different participants and different structures (Fig.~\ref{fig:4}). Of the 629 participants active in either network, 73 (11.6\%) were active in both; of the 125 who traded for payment in the Beta phase, 16 (12.8\%) were. Paid trading took place inside separate groups, not in one market. Of the 253 participants of the paid network, five made only self-payments, and the other 248 fell into eight groups with no payments from one group to another. Payments between the members of the two largest, the groups of 142 and 71 participants described in Section~\ref{sec:4.1}, account for 87.5\% of the amount paid, the rest being self-payments; the other six had 23 or fewer participants and almost no volume (Appendix~\ref{app:C.4} and~\ref{app:C.14}). Payments that match wash-trading patterns were concentrated among participants who both sold and bought (Fig.~\ref{fig:4}a). The free network was one-way distribution from holders to recipients (Fig.~\ref{fig:4}b). Ties did not last in either network: in every quarter, at least 60\% of the trading pairs appeared for the first time (Appendix~\ref{app:C.4} and Fig.~\ref{fig:C2}).

\begin{figure}[!htbp]
\centering
\includegraphics[width=1\linewidth]{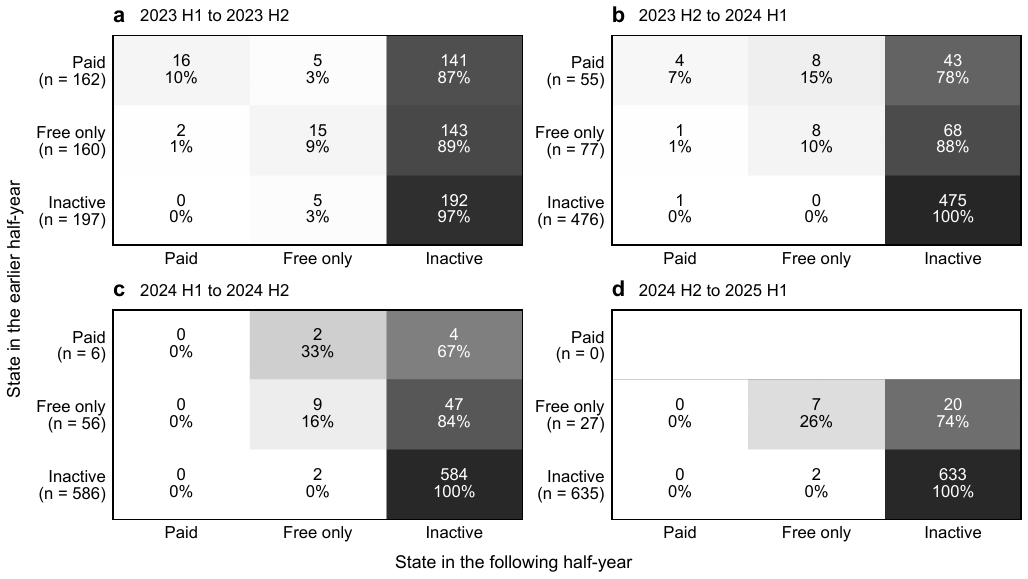}
\caption{Transitions of participant states between consecutive half-years. Panels (a) to (d) show the four transitions from the first half of 2023 to the first half of 2025. Rows are the state in the earlier half-year ($n$ is the number of participants in that state) and columns the state in the following half-year. The darker shading indicates a larger share. No participant was in the Paid state in the second half of 2024. Paid: party to a paid transaction; Free only: free distribution or orders only; Inactive: no activity.}\label{fig:5}
\end{figure}

Most participants in paid trading did not trade again (Fig.~\ref{fig:5}). Of the 162 who made paid transactions in the first half of 2023, 16 (9.9\%) did so again in the next half-year. Of the 201 who made them in 2023, none made one from the second half of 2024 onward, and 195 (97.0\%) were not active at all. Only the other six moved from paid trading to free distribution; the free distribution that continued afterward was used by participants who had never traded for payment. Of the 125 participants in paid trading during the Beta phase, nine (7.2\%) appear in any transaction after it. Activity was short throughout: over the whole period, 52.7\% of participants were active on a single day (Appendix~\ref{app:C.4}). Removing the purchases that meet the strict criterion does not change these results (Appendix Table~\ref{tab:C6}).

\subsection{Operational layer and decision rights (RQ4)}\label{sec:4.4}

The availability and survival of the ecosystem depended not on the decentralized base layer but on the operational and decision-rights layers, each controlled by a single entity.

Participants and assets were dispersed, whereas each layer of the ecosystem was dominated by one entity (Table~\ref{tab:5}). The Nakamoto coefficient at 51\% is between 6 and 33 for the six groups of participants and 60 for assets, but 1 for marketplaces, templates, and Provider operators: the official Ocean Market accounts for 79.0\% of orders and the official Provider for 88.3\% (Appendix Table~\ref{tab:C4}).

\begin{table}[!htbp]
\caption{Number of entities, Nakamoto coefficient at 51\% and 33\%, share of the largest entity, and Gini coefficient by subsystem.}\label{tab:5}
\begin{tabular}{@{}L{0.300}R{0.100}R{0.150}R{0.150}R{0.160}R{0.140}@{}}
\toprule
Group: subsystem (quantity) & Entities & Nakamoto coefficient (51\%) & Nakamoto coefficient (33\%) & Share of the largest entity & Gini coefficient \\
\midrule
Participants: sellers (amount received) & 161 & 7 & 3 & 23.6\% & 0.867 \\
\tblrowsep
Participants: buyers (amount paid) & 161 & 6 & 3 & 21.4\% & 0.871 \\
\tblrowsep
Participants: payers (orders placed) & 604 & 27 & 7 & 12.9\% & 0.725 \\
\tblrowsep
Participants: holders (orders received) & 265 & 13 & 7 & 6.4\% & 0.753 \\
\tblrowsep
Participants: free distributors (distributions) & 98 & 6 & 4 & 12.1\% & 0.783 \\
\tblrowsep
Participants: free recipients (acquisitions) & 427 & 33 & 11 & 12.3\% & 0.630 \\
\tblrowsep
Assets: assets (orders) & 937 & 60 & 25 & 3.7\% & 0.669 \\
\tblrowsep
Application layer: marketplaces (orders) & 15 & 1 & 1 & 79.0\% & 0.867 \\
\tblrowsep
Application layer: templates (datatokens) & 2 & 1 & 1 & 67.2\% & 0.172 \\
\tblrowsep
Operational layer: Provider operators (orders, by the Provider that encrypted the asset metadata) & 5 & 1 & 1 & 88.3\% & 0.751 \\
\botrule
\end{tabular}
\end{table}

\begin{figure}[!htbp]
\centering
\includegraphics[width=1\linewidth]{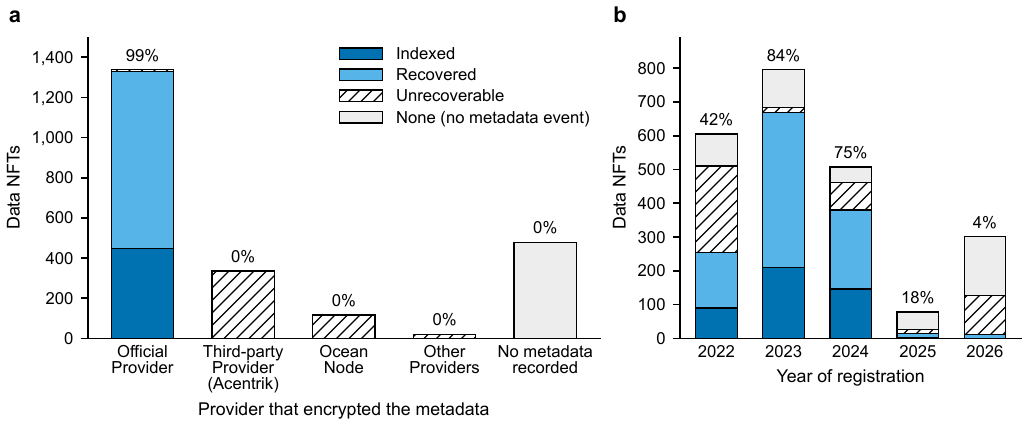}
\caption{Retrieval of metadata by data NFT. (a) By the Provider that encrypted the metadata and (b) by year of registration. The classes are defined in Table~\ref{tab:2}. Numbers above the bars are the shares of assets whose metadata were obtained (Indexed plus Recovered).}\label{fig:6}
\end{figure}

In the operational layer, the metadata of an asset could be read only as long as the Provider that had encrypted them kept responding (Fig.~\ref{fig:6}). Of the records encrypted by the official Provider, which is still running, 99.1\% were recovered. Of the 479 that could not be recovered, 471 were encrypted by a Provider that no longer responds, among them 335 (15\% of all assets) by the Providers of Acentrik and 116 (5\%) by an Ocean Node operated by the foundation (Appendix~\ref{app:B.2}). The Acentrik assets had been in use: they received 11.4\% of all orders and 68.5\% of all re-uses. The data NFTs and datatokens remain on-chain, but the information identifying the underlying data can no longer be read; for 404 of the 479 assets, the only names on the ledger are defaults assigned by the front end (Appendix~\ref{app:C.11}).

In the decision-rights layer, the rules written into the contracts were in few hands as well. The contract that sets the protocol fees is owned by a multisignature wallet that either of its two signers can operate alone, and the contract that approves the templates by a single address. In July 2022, the protocol fee was raised to 100\% in response to an attack and returned to 0.1\% three weeks later (Appendix~\ref{app:C.12}; \citealp{oceanprotocol2022}). The reward rule, the merger, and the withdrawal took effect without any change to these contracts.

After the token merger, activity disappeared without moving elsewhere (Fig.~\ref{fig:2}b). Purchases in mOCEAN had ended in February 2024, before the merger was announced, and in the 22 months from the start of conversion, Polygon recorded 200 orders, 162 of them in the first four months. Activity did not move to the destination chain: among the smart contract executions scanned on the Fetch.ai (ASI) chain, 4,775 refer to Ocean-related contracts, and none qualifies as data trading (Section~\ref{sec:3.3.7}).

Participants did not move either (Table~\ref{tab:6}): of the 749 externally owned addresses traced, 22 (2.9\%) converted tokens through the official contract, and for 634 (84.6\%) we found no record of migration (Appendix~\ref{app:C.5}). Nor did they continue on other deployments of the protocol: on Optimism, Ethereum, and Base, 17 of the 749 addresses (2.3\%) appear as publishers or acquirers, none of them on or after July 1, 2024. Registrations continued on these networks, but through other addresses and with almost no exchange (Appendix~\ref{app:A.5} and Table~\ref{tab:A3}).

\begin{table}[!htbp]
\caption{Tracing of externally owned addresses to the destination chain, by group. The columns report separate checks and do not sum to n.}\label{tab:6}
\fontsize{7bp}{8.5bp}\selectfont
\begin{tabular}{@{}L{0.250}R{0.060}R{0.110}R{0.190}R{0.130}R{0.130}R{0.130}@{}}
\toprule
Group & n & Public key recovered & Account from the same key on the destination chain (with outgoing transactions) & Converted OCEAN to FET & Still holding (not converted) & No record of migration \\
\midrule
All externally owned addresses & 749 & 647 & 2 (0) & 22 (2.9\%) & 83 & 634 \\
\tblrowsep
Of which participants in the trading network & 634 & 567 & 2 (0) & 22 (3.5\%) & 81 & 521 \\
\tblrowsep
Sellers (received paid revenue) & 156 & 113 & 0 (0) & 10 (6.4\%) & 22 & 123 \\
\tblrowsep
Buyers (made a paid purchase) & 158 & 158 & 0 (0) & 9 (5.7\%) & 30 & 117 \\
\tblrowsep
Payers of orders & 566 & 566 & 2 (0) & 18 (3.2\%) & 73 & 466 \\
\tblrowsep
Any record on or after July 1, 2024 & 70 & 54 & 0 (0) & 0 (0\%) & 6 & 64 \\
\botrule
\end{tabular}
\end{table}

\section{Discussion}\label{sec:5}

\subsection{Answer to the main question}\label{sec:5.1}

The decentralized data marketplace did not become a sustained market because none of the four promises held in operation. Paid trading appeared under a reward rule set by the foundation and all but disappeared in the week in which that rule changed (RQ1). Datatokens were consumed as access vouchers, as the default of the official marketplace presented them, and were not held or resold as assets (RQ2). Those who traded for payment did not stay, and free distribution was used by other participants (RQ3). The availability of assets and the survival of the ecosystem depended on the operational and decision-rights layers, each controlled by a single entity (RQ4). The answers to RQ1, RQ2, and RQ4 point to the same place: the base layer worked as designed, and each promise failed in a layer above it, in which one entity set the conditions. These were the reward rule and the merger in the decision-rights layer, the default template in the application layer, and the Providers in the operational layer. RQ3 records the result: participants left. The records do not show why real demand did not arise; Section~\ref{sec:5.2} narrows the candidates. Table~\ref{tab:7} lists what each observation adds to prior research.

\begin{table}[!htbp]
\caption{Additions to prior research for each promise of the decentralized design.}\label{tab:7}
\begin{tabular}{@{}L{0.270}L{0.730}@{}}
\toprule
Promise (RQ) & Addition to prior research \\
\midrule
An open, thick multilateral market (RQ1) & Removing the intermediary and its fees does not make a thin market thick. Where transactions are rewarded and fees are low, volume is cheap to create and does not indicate thickness \\
\tblrowsep
Data as an asset (RQ2) & Tokenizing an access right does not change the nature of the good. How a token is used is determined not by what the base layer permits but by the default of the marketplace \\
\tblrowsep
Direct and continuing trading relationships among participants (RQ3) & The shift from paid to free is not a change in the behavior of the same participants but a replacement of participants. Active free distribution does not indicate a functioning market \\
\tblrowsep
Permanence and decentralized governance (RQ4) & New intermediaries appear in the operational layer, and when one of them stops responding, metadata become unreadable. Paid volume and the survival of the ecosystem both followed decisions taken in the decision-rights layer \\
\botrule
\end{tabular}
\end{table}

\subsection{Why the market remained thin (RQ1)}\label{sec:5.2}

Research on centralized data marketplaces attributes the lack of thickness to the difficulty of assessing data quality without provenance, the challenge of bootstrapping and scaling a marketplace, and the cost of one-on-one negotiation \citep{azcoitia2022,kennedy2022,koutroumpis2020}. The decentralized design removed one further obstacle, the need to trust and pay an intermediary: fees were 0.1\% of the amount paid, and no intermediary took part in settlement. Trading stayed thin nevertheless; in this market at least, the intermediary and its fees were therefore not what kept it thin. The records also speak against two other explanations. Price was not the barrier: outside the Beta phase the median price was 1 mOCEAN, and free assets were available throughout, yet acquisitions remained few (Fig.~\ref{fig:2}b). A downturn in crypto markets would not end paid volume within one week, and free acquisitions and orders continued after it. Three explanations remain. The first is the effort of using wallets and tokens, which did not prevent trading while volume was rewarded but may have kept away buyers outside the crypto community. The second is the difficulty of verifying data and of finding counterparties, which automated settlement does not reduce (Section~\ref{sec:2.1}). The third is supply: the assets that attracted payment (Section~\ref{sec:4.1}) do not appear to be the proprietary data that firms hesitate to share.

Platform research treats the subsidy of one side of the market as a basic property of two-sided markets \citep{rochet2003}. Ocean attached the subsidy not to participants but to transactions, by rewarding consume volume, and the fee of 0.1\% that removed the cost of intermediation then became almost the entire cost of creating volume. Volume arose in two forms: a ring of addresses that sold to and bought from one another, and repeated purchases among a few large buyers and sellers, in which the sellers often earned rewards on their own sales (Section~\ref{sec:4.1}). On NFT marketplaces that rewarded trading with their own tokens, rewards likewise made wash trading profitable, and it accounted for about 85\% of the volume of one of them \citep{chen2024,lamorgia2023}. Both forms ended when the reward rule changed, and the addresses of the ring did not appear again. A subsidy on transactions could buy volume but not participants, which is consistent with the argument that a tokenized platform lacks an owner who would subsidize participation \citep{sockin2023}. We add that high trading volume can coexist with a thin market and even conceal it: where transactions are rewarded, listings and trading volume cannot serve as indicators of thickness.

\subsection{What tokenization did not change (RQ2)}\label{sec:5.3}

Data marketplace research notes that there are no ownership rights in data and that what is traded is access and use under a license \citep{spiekermann2019}. The decentralized design promised to turn this access right into an asset that can be held, transferred, and resold by issuing it as an ERC-20 token \citep{mcconaghy2022}. In the records, the tokenized access rights were not used as assets (Section~\ref{sec:4.2}).

Two reasons explain this outcome. The first is the nature of the good. A datatoken represents a single access to specific data and has value only for a buyer who needs that data; such a buyer uses it at once, and no one else has a reason to hold it. Information is an input into the decision problem of its buyer, and buyers are heterogeneous \citep{bergemann2019}; a good that each buyer values differently does not readily acquire a market price, and no common price emerged. Tokenizing a right does not change what that right confers. The second reason is governance. Datatokens and their templates are boundary resources, through which a platform owner enables and at the same time shapes the behavior of third parties \citep{ghazawneh2013}. At the base layer, anyone could hold and transfer a datatoken; at the application layer, the default template of the official marketplace presented it as a voucher to be consumed on the spot.

We add that what a boundary resource means to its users is determined not in the layer where it is defined but in the layer where it is presented to them. The default is a reasonable design for consumers, and we do not claim that it prevented data from becoming an asset.

\subsection{Why participants did not stay (RQ3)}\label{sec:5.4}

The exit of participants matches prior reports that early marketplaces have largely disappeared \citep{kennedy2022} and that organizations that cannot appropriate value refrain from sharing data \citep{nienstedt2025}. \citet{ammann2025} report that publishers (providers, in their terms) in a marketplace-type ecosystem either sell or donate data, which resembles the shift from paid trading to free distribution that we observe. In the transaction records, however, sellers did not turn to free distribution: of the addresses that traded for payment in the Beta phase, 12.8\% also took part in free distribution, and 7.2\% appear in any transaction afterward. We add that what appears in interviews at one point in time as a publisher's choice between selling and donating appears in longitudinal records as a replacement of participants, at least at the level of addresses.

\subsection{On whom availability and survival depended (RQ4)}\label{sec:5.5}

Prior research shows that new intermediaries emerge despite the promise of disintermediation and that decentralized ideals give way to central governance roles (Feulner et al., 2025; Kernstock et al., 2025; Section~\ref{sec:2.4}). It does not show which concentration leads to which outcome.

Our observations make this link concrete for two layers. In the operational layer, new intermediaries appeared not in contracting and settlement but in the discovery and delivery of assets: the official marketplace and the index in discovery, and the Provider in delivery. Because the metadata of each asset were encrypted with a key held by a single Provider, the metadata of one in five assets became unreadable when the Providers that had encrypted them stopped responding. A centralized marketplace becomes unusable when its operator withdraws; here, the record that an asset exists remained on the ledger, but its description could no longer be read, and the asset became unusable in practice. The Provider and the official marketplace were bottlenecks of the kind that ecosystem research regards as an integral part of ecosystems \citep{jacobides2018}, although both were components that anyone could run. The central roles that \citet{kernstock2025} describe were introduced deliberately in response to growth, whereas no governance arrangement assigned a central role to the official Provider and marketplace; they held it because almost all users kept using them. We add that, in an ecosystem that claims decentralized governance, a central role can arise de facto, without anyone having defined it, and then persist.

In the decision-rights layer, the reward program, the token merger, and the withdrawal were decisions of the foundation \citep{oceanprotocol2023a,oceanprotocol2024a,oceanprotocol2025b}, which also operated the official marketplace and Provider, and even the fees and templates written into the contracts could be changed with a single signature (Section~\ref{sec:4.4}).

Paid volume all but ceased in the week in which rewards were capped, a year before the merger was announced; after the merger, activity almost ceased without moving elsewhere. We do not claim that the merger and the withdrawal caused the decline of paid trading, which preceded them. Our claim is that the authority to change the conditions of the ecosystem lay with the operator, that participants could only accept its decisions or leave, and that they left.

These observations can be read as decoupling, in which an organization adopts the formal structure expected of it to maintain legitimacy while carrying out its actual activities differently \citep{meyer1977}: decentralization was implemented in the base layer and presented as the basis for trusting the ecosystem, while daily operation and key decisions rested with a few entities. Electronic markets research holds that a decentralized market without intermediaries would not be considered a platform \citep{alt2020a}. Ocean was a platform with an owner: settlement was decentralized, whereas discovery, delivery, and decision-making were concentrated. Assigning such a case to one type of platform \citep{lage2022} or to one point between centralization and decentralization \citep{kernstock2025} does not capture it; concentration has to be reported layer by layer.

\subsection{Theoretical implications}\label{sec:5.6}

Beyond this case, the additions in Sections~\ref{sec:5.2} to~\ref{sec:5.5} have three implications. For research on thin data markets (RQ1 and RQ3), thickness comes from attracting a sufficient proportion of potential participants \citep{roth2009}, not from removing the intermediary; where transactions are rewarded, real demand and the retention of participants have to be measured separately from volume. For research on tokenization (RQ2), what a token standard permits does not reveal how users will use the token, which depends on the right that it represents and on the marketplace that presents it \citep{sockin2023,tonnissen2020}. For research on the governance of platforms and data ecosystems (RQ4), decentralization should be described by layer and by degree, with participants and layers measured on separate axes. In this case, the rise and fall of paid volume, the loss of metadata, and the end of activity all followed the most concentrated layers; whether this holds for decentralized markets in general is a proposition for comparative research. The question to ask is not whether an ecosystem is decentralized but which layer depends on whom.

\subsection{Practical implications}\label{sec:5.7}

Designers of decentralized data marketplaces and data spaces need to ensure the availability of asset metadata separately from the permanence of the asset itself: encrypting metadata with the key of a single Provider makes an asset unidentifiable once that Provider stops. Threshold decryption by several parties, key escrow, an option to publish metadata in plaintext, and a handover procedure at the end of operation would reduce this dependence. The default of the official marketplace acts as a de facto standard and should be treated as part of governance, not as a neutral technical choice.

For firms considering participation, investors, and researchers who evaluate a market, the number of registered assets, the trading volume, and the number of addresses did not indicate a functioning market in this case. More informative indicators are the amount paid net of wash trading and outside rewarded periods, the share of participants who trade repeatedly, and the number of entities that perform the functions of each layer.

For policy makers who build infrastructure for data sharing, decentralizing the base layer does not remove dependence on an operator: assets can still become undiscoverable, metadata can be lost, and the base token or the rules can be changed unilaterally. Rules for data intermediation services and data spaces \citep{eudga2022} could require platforms that claim decentralized governance to disclose who runs the operational layer, who holds decision rights, and how assets and metadata will be handled when operation ends.

\subsection{Limitations}\label{sec:5.8}

This study has five limitations. First, a participant is an address, and actors who use several addresses are not identified; address clustering heuristics \citep{victor2020} were not applied because their error rate cannot be quantified. The number of participants is therefore an upper bound on the number of actors, concentration is underestimated, the share of wash trading yields only an upper bound on revenue based on real demand, and rewards collected at another address cannot be linked to a trader (Appendix~\ref{app:C.13} and~\ref{app:C.14}). Second, metadata were obtained for 58.1\% of the assets, and those without metadata are skewed toward free distribution and re-use, which biases the analyses that use metadata. Fees charged by Providers are not recorded on-chain, and transfers of datatokens between addresses were not collected: the supply and balances read from the contracts show no resale by acquirers, but a datatoken that left an address and later returned would not be detected (Appendix~\ref{app:C.10}). Third, migration through an exchange or under a different key cannot be detected, so the number of migrations we report is a lower bound. Fourth, this is a case study of one deployment of one protocol, and other decentralized data marketplaces will not necessarily follow the same course. On three other networks, we checked only whether the traced addresses reappear, and four networks were not examined (Appendix~\ref{app:A.5}); participants may have continued there or under other addresses. Fifth, the observation period overlaps with fluctuations in the crypto market as a whole, and we do not separate their effect on registrations and free use from factors specific to this market.

\section{Conclusion}\label{sec:6}

This study asked why a decentralized data marketplace did not become a sustained market, and it tested the four promises of the design against the complete on-chain records of Ocean Protocol's Polygon deployment over 47 months. None of them held. Paid volume followed a reward rule set by the foundation: 99.9\% of the amount paid fell within 20 weekly rounds, about half of it cannot be distinguished from wash trading, and volume all but ceased in the week in which the rule changed. Datatokens were consumed as access vouchers rather than held as assets. Those who traded for payment did not stay. The functions that support availability and survival resided in the operational and decision-rights layers, each controlled by a single entity: asset metadata became unreadable when the Providers holding their keys stopped responding, and after the token merger, activity disappeared without moving to the network of the merged project or to the other networks that we examined. The market was decentralized in design and concentrated in operation.

Future research should apply the layer framework to other decentralized data marketplaces and to data spaces under federated governance, to show which concentration leads to which outcome. It should also examine the demand side through surveys or interviews, because transaction records do not show why buyers did not search and purchase, and extend the observation to deployments on other networks. As long as platforms that claim decentralization continue to be proposed, their promises should be tested against records of actual transactions rather than against design proposals.

\backmatter

\bmhead{Acknowledgements}

This study was supported by JSPS KAKENHI Grant Number JP25K00153 and by JST PRESTO Grant Number JPMJPR2369.

\begin{appendices}

\section{Data collection and validation}\label{app:A}
\setcounter{table}{0}\setcounter{figure}{0}

This appendix documents the data used in the main text: the events and the observation period (Section~\ref{app:A.1}), the consistency checks (Section~\ref{app:A.2}), the resolution of buyers and holders (Section~\ref{app:A.3}), the formal definitions of the wash-trading patterns (Section~\ref{app:A.4}), the other networks on which the protocol is deployed (Section~\ref{app:A.5}), and the sources of the collections (Section~\ref{app:A.6}).

\subsection{Events and observation period}\label{app:A.1}

The data are the events emitted by the smart contracts of Ocean Protocol version 4 on Polygon. Table~\ref{tab:A1} lists the types of events used in the analysis, the contracts that emit them, their counts, and the dates of the first and last records. One of the 2,373 exchange transactions is a sale of a datatoken back to the exchange, so the analysis covers 2,372 purchases. The last paid purchase was recorded on April 30, 2024 and the last re-use on July 17, 2024; only free acquisitions and orders were recorded after that. Registrations of datatokens and metadata events are recorded until May 21, 2026, but the analysis of trading covers the period until April 23, 2026, when the last order was recorded.

Registrations continued in 2026 without any use (Section~\ref{sec:4.1}). Of the 301 datatokens registered in 2026, 185 belong to two of the 27 owners of the data NFTs, 175 have no metadata event, and 106 had their metadata encrypted by an Ocean Node; none was acquired or ordered.

\begin{table}[!htbp]
\caption{Events used in the analysis: counts and periods.}\label{tab:A1}
\begin{tabular}{@{}L{0.500}R{0.120}R{0.190}R{0.190}@{}}
\toprule
Event (event name; emitting contract) & Count & First record & Last record \\
\midrule
Registration of datatokens (TokenCreated; factory / data NFT) & 2,312 & 2022-05-30 & 2026-05-21 \\
\tblrowsep
Data NFTs & 2,286 & 2022-05-30 & 2026-05-21 \\
\tblrowsep
Setup of fixed-rate exchanges (ExchangeCreated; fixed-rate exchange) & 1,055 & 2022-05-31 & 2026-05-21 \\
\tblrowsep
Setup of dispensers (DispenserCreated; dispenser) & 863 & 2022-05-30 & 2026-05-11 \\
\tblrowsep
Paid purchases (Swapped; fixed-rate exchange) & 2,372 & 2022-06-09 & 2024-04-30 \\
\tblrowsep
Sale back to the exchange (Swapped; fixed-rate exchange) & 1 & 2023-10-25 & 2023-10-25 \\
\tblrowsep
Free acquisitions (TokensDispensed; dispenser) & 1,816 & 2022-05-30 & 2026-04-23 \\
\tblrowsep
Orders (OrderStarted; datatoken) & 4,413 & 2022-05-30 & 2026-04-23 \\
\tblrowsep
Re-uses (OrderReused; datatoken) & 203 & 2022-06-10 & 2024-07-17 \\
\tblrowsep
Registration and update of the encrypted metadata (MetadataCreated, MetadataUpdated; data NFT) & 3,163 & 2022-05-30 & 2026-05-21 \\
\botrule
\end{tabular}
\end{table}

\subsection{Consistency checks}\label{app:A.2}

We confirmed that the collected records are consistent with one another. All events for the setup of exchanges and dispensers, purchases, free acquisitions, orders, and re-uses refer to a registered datatoken. For all 4,413 transactions that contain an order, the execution result could be retrieved, and all of them succeeded. In no purchase is the amount received by the holder, that is, the amount paid less all fees, negative. No event identifier is duplicated. For 195 of the 203 re-uses, the original order is found among the recorded orders; the other 8 refer to another re-use as the original order. A total of 1,808 data NFTs (79.1\%) have at least one metadata event, and for the remaining 478, metadata were never registered (Appendix~\ref{app:B}).

\subsection{Resolution of buyers and holders, and abandoned assets}\label{app:A.3}

Some records name a contract rather than a participant, so two corrections are applied. First, under the Enterprise template, the purchaser recorded by the exchange is the datatoken contract itself, so we identify the buyer as the payer of the order in the same transaction. Second, the holder of an asset is resolved in the following order of priority: the owner of the exchange, the owner of the dispenser (excluding shared contracts), the current payment collector, and the owner of the data NFT.

The exclusion of shared contracts is needed for the following reason. Of the 863 dispensers, 832 (96.4\%) were created in the name of the factory contract, the shared contract through which assets are registered, not of the publisher. If this name were taken as the holder, the factory contract would be the holder of 832 assets, and 41.4\% of the purchases, free acquisitions, and orders would have this single contract as the receiving party. After the correction, this concentration disappears, and a holder is resolved for every asset (Table~\ref{tab:C5} reports concentration after the correction).

For 126 assets, both the payment collector and the owner of the data NFT are the burn address, and we treat these assets as one node in the analysis. All were registered in 2022 with the Enterprise template. None had a paid purchase, and all of their 220 orders (5.0\% of all orders) were placed together with a free acquisition, so that merging them into one node does not affect the analysis of paid trading.

\subsection{Formal definitions of the wash-trading patterns}\label{app:A.4}

Section~\ref{sec:3.3.6} describes the four patterns in words; this section defines them formally. Let $P$ be the set of the 2,315 purchases in mOCEAN for which the holder is identified. A purchase $p \in P$ has a buyer $b_{p}$, a holder $h_{p}$, an asset $a_{p}$, a time $t_{p}$, and an amount paid $v_{p}$. Self-payments and round trips are the sets

\begin{equation}
W_{\mathrm{self}} = \{\, p \in P : b_{p} = h_{p} \,\}
\label{eq:A1}
\end{equation}

\begin{equation}
W_{\mathrm{round}} = \{\, p \in P : \exists\, q \in P \ \text{with}\ b_{q} = h_{p},\ h_{q} = b_{p},\ |t_{q} - t_{p}| \le 7\ \text{days} \,\}
\label{eq:A2}
\end{equation}

Because $q = p$ satisfies the condition in \eqref{eq:A2} when $b_{p} = h_{p}$, every self-payment is also a round trip. For the three-party cycle, the period is divided into consecutive 30-day windows that start on the day of the first purchase. Let $k(p)$ be the window that contains $t_{p}$, let $G_{k}$ be the directed graph whose edges are the pairs $(b_{q}, h_{q})$ of the purchases $q \notin W_{\mathrm{self}}$ made in window $k$, and let $C_{k}$ be the set of edges of $G_{k}$ that lie on a directed cycle of length three. The purchases on three-party cycles are

\begin{equation}
W_{\mathrm{cycle}} = \{\, p \in P \setminus W_{\mathrm{self}} : (b_{p}, h_{p}) \in C_{k(p)} \,\}
\label{eq:A3}
\end{equation}

A cycle that spans two windows is therefore not detected. Repeated purchases, in which the same buyer purchases the same asset five or more times, are

\begin{equation}
W_{\mathrm{repeat}} = \{\, p \in P : |\{\, q \in P : b_{q} = b_{p},\ a_{q} = a_{p} \,\}| \ge 5 \,\}
\label{eq:A4}
\end{equation}

The strict and broad criteria are the unions

\begin{equation}
W_{\mathrm{strict}} = W_{\mathrm{self}} \cup W_{\mathrm{round}} \cup W_{\mathrm{cycle}}, \qquad W_{\mathrm{broad}} = W_{\mathrm{strict}} \cup W_{\mathrm{repeat}}
\label{eq:A5}
\end{equation}

The amount attributed to a set $W$ is the sum of $v_{p}$ over the purchases in $W$, and its share is taken of the total amount paid in $P$ (Table~\ref{tab:3} and Equation~\ref{eq:2} of the main text).

\subsection{Other networks: Share of Polygon and reappearance of participants}\label{app:A.5}

Polygon holds 97.5\% of the datatokens created on the five networks that the protocol supported in March 2023 (Table~\ref{tab:A2}; Section~\ref{sec:3.1}). Ocean Protocol is deployed on networks other than Polygon. To place the Polygon deployment among them, we queried the factory contract on each network, which counts the data NFTs and the datatokens that it has created, and the fixed-rate exchange, which counts the exchanges set up. On November 28, 2026, the five networks supported in March 2023 held 2,380 datatokens, of which 2,321 were on Polygon; the three networks added later held another 591, of which 478 were on Optimism. The count for Polygon exceeds the 2,312 datatokens in our data by nine, which were registered after our collection.

The factory on Polygon also reports 1,365 data NFTs for which no datatoken was created, 1,083 of them created by a single address under machine-generated names; they cannot be priced, acquired, or ordered and are not analyzed (Section~\ref{sec:3.2}).

\begin{table}[!htbp]
\caption{Data NFTs, datatokens, and fixed-rate exchanges created by the contracts of Ocean Protocol, by network (November 28, 2026).}\label{tab:A2}
\begin{tabular}{@{}L{0.260}R{0.110}R{0.150}R{0.170}R{0.160}R{0.150}@{}}
\toprule
Network & Data NFTs & Datatokens & Share of datatokens among the five networks & Share of datatokens among all networks & Fixed-rate exchanges \\
\midrule
Ethereum & 49 & 48 & 2.0\% & 1.6\% & 30 \\
\tblrowsep
Polygon & 3,660 & 2,321 & 97.5\% & 78.1\% & 1,059 \\
\tblrowsep
BNB Smart Chain & 2 & 2 & 0.1\% & 0.1\% & 2 \\
\tblrowsep
Energy Web Chain & 1 & 1 & $<$0.1\% & $<$0.1\% & 0 \\
\tblrowsep
Moonriver & 8 & 8 & 0.3\% & 0.3\% & 1 \\
\tblrowsep
Five networks supported in March 2023 & 3,720 & 2,380 & 100.0\% & 80.1\% & 1,092 \\
\tblrowsep
Optimism & 511 & 478 & --- & 16.1\% & 3 \\
\tblrowsep
Oasis Sapphire & 80 & 76 & --- & 2.6\% & 64 \\
\tblrowsep
Base & 38 & 37 & --- & 1.2\% & 0 \\
\tblrowsep
All networks & 4,349 & 2,971 & --- & 100.0\% & 1,159 \\
\botrule
\end{tabular}
\footnotetext{Note: Values returned on November 28, 2026 by the functions getCurrentNFTCount and getCurrentTokenCount of the factory contract and getNumberOfExchanges of the fixed-rate exchange on each network. For Moonriver, the latest block available from the public endpoint was dated August 10, 2026. The count of data NFTs includes those for which no datatoken was created.}
\end{table}

The participants of the Polygon deployment did not continue on the three other networks that we examined (Table~\ref{tab:A3}; Section~\ref{sec:4.4}). Of the 749 addresses traced on Polygon (Section~\ref{sec:3.3.7}), 17 (2.3\%) appear on Optimism, Ethereum, or Base as publishers or acquirers: 15 on Ethereum, 13 of them in 2022, and 4 on Optimism, in 2023 and 2024; two addresses appear on both. None appears on or after July 1, 2024, when the conversion of OCEAN started.

Registrations continued on these networks, but through other addresses and with almost no exchange: 471 datatokens were registered on or after July 1, 2024, 422 of them on Optimism, where one address sent the transactions that registered 454 of the 478 datatokens. From that date, the three networks recorded one purchase and 72 free acquisitions.

For this check, we collected, on Optimism, Ethereum, and Base, the events of the three common contracts (factory, fixed-rate exchange, and dispenser) and the senders of the transactions that contain them. These networks hold 563 of the 650 datatokens registered outside Polygon; Oasis Sapphire, BNB Smart Chain, and Energy Web Chain were not collected, and the scan of Moonriver could not be completed. Publishers and acquirers are defined in the note to Table~\ref{tab:A3}.

\begin{table}[!htbp]
\caption{Registrations and acquisitions on three other networks and reappearance of the addresses traced on Polygon.}\label{tab:A3}
\begin{tabular}{@{}L{0.370}R{0.210}R{0.210}R{0.210}@{}}
\toprule
Indicator & Optimism & Ethereum & Base \\
\midrule
Datatokens registered & 478 & 48 & 37 \\
\tblrowsep
Of which on or after July 1, 2024 & 422 & 12 & 37 \\
\tblrowsep
First and last registration & 2023-11 to 2026-02 & 2022-06 to 2026-06 & 2025-07 to 2026-06 \\
\tblrowsep
Addresses that sent the registration transactions (datatokens registered by the largest) & 12 (454) & 25 (10) & 9 (14) \\
\tblrowsep
Owners of data NFTs & 315 & 27 & 10 \\
\tblrowsep
Paid purchases & 0 & 8 & 0 \\
\tblrowsep
Free acquisitions & 56 & 17 & 23 \\
\tblrowsep
Acquisitions on or after July 1, 2024 & 48 & 2 & 23 \\
\tblrowsep
Last acquisition & 2025-06 & 2024-07 & 2026-06 \\
\tblrowsep
Publishers and acquirers (addresses) & 325 & 46 & 11 \\
\tblrowsep
Of which among the 749 addresses traced on Polygon & 4 & 15 & 0 \\
\tblrowsep
Of which on or after July 1, 2024 & 0 & 0 & 0 \\
\botrule
\end{tabular}
\footnotetext{Note: Events were collected on November 28, 2026. Dates on Optimism are interpolated from the timestamps of 41 blocks. Publishers are the owners of data NFTs and of exchanges and dispensers and the senders of the transactions that register assets or set them up. Acquirers are the senders of the transactions that contain a purchase or a free acquisition and the consumers and payers of the orders in those transactions. Contract addresses of datatokens and data NFTs are not counted as publishers or acquirers.}
\end{table}

\subsection{Sources of the collections}\label{app:A.6}

Table~\ref{tab:A4} lists the sources of the primary data and of the collections that supplement them. Events were scanned from the logs of the contracts through remote procedure call (RPC) endpoints, and states such as owners, supplies, and balances were read by calls to the contracts. Many public endpoints do not return logs from 2022. For the scans on Polygon and Ethereum that supplement the primary data, we used an endpoint only if it returned a known early event, and we checked each response against events already known for the same range of blocks, so that an endpoint that silently omitted logs would be detected.

\begin{table}[!htbp]
\caption{Sources, ranges, and checks of the collections.}\label{tab:A4}
\begin{tabular}{@{}L{0.200}L{0.230}L{0.210}L{0.200}L{0.160}@{}}
\toprule
Collection & Network and source & Blocks or date & Check & Used in \\
\midrule
Events of the primary data (Table~\ref{tab:A1}) & Polygon; logs through RPC endpoints & From block 28,443,969; collected by July 2026 & Consistency checks (Section~\ref{app:A.2}) & All analyses \\
\tblrowsep
Asset metadata & Official index; decryption requests to Providers & August 29 and 30, 2026 & Hash recorded on-chain & Appendix~\ref{app:B} \\
\tblrowsep
Total supply of each datatoken & Polygon; calls to the datatoken contracts & July 5, 2026 & Unchanged on November 28, 2026 for the 199 datatokens with remaining supply & Section~\ref{app:C.10} \\
\tblrowsep
Balances in datatokens with remaining supply & Polygon; calls to the datatoken contracts & Block 98,091,896 (November 28, 2026) & --- & Section~\ref{app:C.10} \\
\tblrowsep
Creation events of the factory & Polygon; logs through a public RPC endpoint (Tenderly) & Blocks 28,443,969 to 98,094,005 & Counters of the factory; all datatokens of the primary data present & Sections~\ref{app:A.5} and~\ref{app:C.11} \\
\tblrowsep
Owners and administrative events & Polygon; contract calls and logs through a public RPC endpoint (Tenderly) & Owners at block 98,095,171; events in blocks 28,443,969 to 98,098,140 & Known creation events of datatokens in each range & Section~\ref{app:C.12} \\
\tblrowsep
Allocations and rewards & Ethereum; logs through a node provider (Infura) & Blocks 14,907,021 to 26,513,084 & 48 known events of the factory & Section~\ref{app:C.13} \\
\tblrowsep
Events on other networks & Optimism, public RPC endpoint; Ethereum and Base, block explorer & November 28, 2026 & Counters of the factory and the exchange & Section~\ref{app:A.5} \\
\tblrowsep
Counters on eight networks (Table~\ref{tab:A2}) & Calls to the factory and the exchange & November 28, 2026 & --- & Section~\ref{app:A.5} \\
\botrule
\end{tabular}
\end{table}

\section{Recovery of asset metadata}\label{app:B}
\setcounter{table}{0}\setcounter{figure}{0}

This appendix describes how the metadata of the assets were recovered (Section~\ref{app:B.1}), how recovery depended on the Provider that had encrypted them (Section~\ref{app:B.2}), and how the assets differ in activity by class of retrieval (Section~\ref{app:B.3}).

\subsection{Procedure}\label{app:B.1}

The metadata of an asset are stored in a DID document (DDO) that follows the W3C specification for decentralized identifiers. We first tried to retrieve this document from the official index (Aquarius). For assets that the index did not return, we used the encrypted metadata recorded in the metadata events emitted by the data NFT. In Ocean version 4, a publisher has a Provider encrypt the metadata before they are recorded on-chain, so decryption has to be requested from the Provider that encrypted them. We therefore sent a decryption request to the Provider address recorded in the event and confirmed that the hash of the returned document matches the hash recorded in the same event.

When the original Provider did not respond, we queried successor nodes (Ocean Nodes), from which no metadata were obtained. The requests were sent on August 29 and 30, 2026. The official Provider, which is still running, also accepted decryption requests from addresses other than the publisher.

By this procedure, each data NFT falls into one of four classes (Table~\ref{tab:2} of the main text): retrieved from the index (Indexed), obtained by decryption (Recovered), with a metadata event but not decryptable (Unrecoverable), and without a metadata event (None). The hashes matched for all 880 recovered documents.

\subsection{Differences by Provider}\label{app:B.2}

Whether the metadata of an asset could be recovered depended on which Provider had encrypted them (Table~\ref{tab:B1}; Section~\ref{sec:4.4}). For assets encrypted by the official Provider, which is still running, 880 of the 888 records for which decryption was attempted (99.1\%) were recovered. Of the 8 that were not, 4 belong to assets that had expired, 3 had a hash mismatch, and 1 had a key mismatch. In contrast, none of the 471 records encrypted by the third-party Provider of Acentrik, by Ocean Node, or by other Providers could be recovered, because these Providers did not respond.

The 335 assets of the third-party platform had been in use: they received 504 orders (11.4\% of all orders), 454 free acquisitions, 50 paid purchases, and 139 re-uses (68.5\% of all re-uses). They were encrypted by seven Provider hosts of that platform: 244 by hosts whose names indicate integration, development, sandbox, or staging environments, and 91 by other hosts. The 116 assets encrypted by Ocean Node had their metadata recorded in 2025 and 2026 and received no orders.

For the concentration of Provider operators (Table~\ref{tab:5} of the main text), each order is assigned to the operator of the Provider that encrypted the metadata of the asset, identified by the registered domain of the host name; we assume that this Provider also served the order. Five operators appear: the official Provider (3,896 orders, 88.3\%), the third-party platform (504, 11.4\%), and three others (13 in total). The service address recorded in the metadata is available only for the assets with metadata; by that address, all 3,890 orders were served by two hosts of the official Provider.

\begin{table}[!htbp]
\caption{Retrieval of metadata by the Provider that encrypted them (by data NFT).}\label{tab:B1}
\fontsize{7bp}{8.5bp}\selectfont
\begin{tabular}{@{}L{0.281}R{0.125}R{0.125}R{0.125}R{0.156}R{0.078}R{0.110}@{}}
\toprule
Provider that encrypted the metadata & Data NFTs & Indexed & Recovered & Unrecoverable & None & Recovery rate \\
\midrule
Official Provider (running) & 1,337 & 449 & 880 & 8 & 0 & 99.1\% \\
\tblrowsep
Third-party Provider (Acentrik) & 335 & 0 & 0 & 335 & 0 & 0.0\% \\
\tblrowsep
Ocean Node & 116 & 0 & 0 & 116 & 0 & 0.0\% \\
\tblrowsep
Other Providers & 20 & 0 & 0 & 20 & 0 & 0.0\% \\
\tblrowsep
No metadata event & 478 & 0 & 0 & 0 & 478 & --- \\
\tblrowsep
Total & 2,286 & 449 & 880 & 479 & 478 & 64.8\% \\
\botrule
\end{tabular}
\footnotetext{Note: The Provider is the one recorded in the last metadata event of each data NFT. The recovery rate is the share of Recovered in the sum of Recovered and Unrecoverable.}
\end{table}

\subsection{Differences in activity by class of retrieval}\label{app:B.3}

Assets with and without metadata differ in activity, so the analyses that use metadata do not represent all assets (Table~\ref{tab:B2}; Sections~\ref{sec:3.2} and~\ref{sec:5.8}). Unrecoverable assets were mainly distributed for free, and a larger share of them were re-used. The share of assets that received an order is almost the same for Indexed and Recovered assets, but Recovered assets have more orders and more paid purchases; an analysis that relies on the index alone therefore misses the actively traded assets. Chi-square tests reject the hypothesis that the class is independent of each behavior (setup of a route, acquisition, order, and re-use) in every case ($p < 0.001$).

\begin{table}[!htbp]
\caption{On-chain activity by class of metadata retrieval (by data NFT).}\label{tab:B2}
\fontsize{7bp}{8.5bp}\selectfont
\begin{tabular}{@{}L{0.170}R{0.070}R{0.110}R{0.110}R{0.110}R{0.090}R{0.110}R{0.110}R{0.120}@{}}
\toprule
Class & n & Route set & Acquired & Ordered & Re-used & Orders & Paid purchases & Free acquisitions \\
\midrule
Indexed & 449 & 86.6\% & 52.8\% & 57.5\% & 1.1\% & 1,136 & 419 & 627 \\
\tblrowsep
Recovered & 880 & 84.8\% & 51.6\% & 55.8\% & 0.3\% & 2,754 & 1,894 & 725 \\
\tblrowsep
Unrecoverable & 479 & 94.6\% & 39.2\% & 39.2\% & 10.6\% & 523 & 60 & 463 \\
\tblrowsep
None & 478 & 66.1\% & 0.2\% & 0.0\% & 0.0\% & 0 & 0 & 1 \\
\botrule
\end{tabular}
\end{table}

\section{Supplementary analyses}\label{app:C}
\setcounter{table}{0}\setcounter{figure}{0}

The sections of this appendix support the results in Section~\ref{sec:4}. Sections~\ref{app:C.1} and~\ref{app:C.8} are reference tables that list the key indicators and the counts of participants used in the analyses. For RQ1 (Section~\ref{sec:4.1}), Section~\ref{app:C.2} reports the phases of the reward program and the timing of paid volume, Section~\ref{app:C.13} the rewards distributed, Section~\ref{app:C.14} the two groups in which paid volume moved, Section~\ref{app:C.7} the content of the assets purchased, and Section~\ref{app:C.9} the sensitivity of the wash-trading patterns to their thresholds.

For RQ2 (Section~\ref{sec:4.2}), Sections~\ref{app:C.3}, \ref{app:C.10}, and~\ref{app:C.11} report the types of orders and of use, the supply of datatokens, and the channels of registration. For RQ3 (Section~\ref{sec:4.3}), Section~\ref{app:C.4} reports the structure of the networks and the retention of participants. For RQ4 (Section~\ref{sec:4.4}), Sections~\ref{app:C.5} and~\ref{app:C.12} report the tracing of participants after the merger and the administration of the contracts; Table~\ref{tab:C4} and the last paragraph of Section~\ref{app:C.11} also bear on this question. Section~\ref{app:C.6} repeats the main indicators without the purchases that match wash-trading patterns or fall in the Beta phase.

\subsection{Key indicators}\label{app:C.1}

Table~\ref{tab:C1} is a reference table that lists the key indicators used in Section~\ref{sec:4}.

\begin{table}[!htbp]
\caption{Key indicators (Polygon, May 2022 to April 2026).}\label{tab:C1}
\begin{tabular}{@{}L{0.406}L{0.228}L{0.366}@{}}
\toprule
Indicator & Value & Notes \\
\midrule
Registered datatokens / data NFTs & 2,312 / 2,286 & Standard 759 (32.8\%), Enterprise 1,553 (67.2\%) \\
\tblrowsep
Orders (OrderStarted) / re-uses (OrderReused) & 4,413 / 203 & 937 assets received an order (40.5\%) \\
\tblrowsep
Paid purchases (Swapped) & 2,372 & 2022-06 to 2024-04; 422 assets with a purchase (18.3\%) \\
\tblrowsep
Free acquisitions (TokensDispensed) & 1,816 & 2022-05 to 2026-04 \\
\tblrowsep
Share of purchases settled in mOCEAN (by count) & 97.6\% & 45 purchases in USDC, 48.7 USDC in total \\
\tblrowsep
Total amount paid in mOCEAN & About 41.99 million mOCEAN & Holders 99.90\%, protocol 0.10\%, marketplaces about 0\% \\
\tblrowsep
Share of the amount paid in 2022-12 to 2023-03 & 98.8\% & Concentrated in 4 months \\
\tblrowsep
Realized price: median / maximum & About 4,855 / 114,114 mOCEAN & Ranges from about 1 to more than 100,000, with several peaks \\
\tblrowsep
Gini coefficient of orders (assets with an order / all registered assets) & 0.669 / 0.866 &  \\
\tblrowsep
Gini coefficient of the amount paid (assets with a purchase / all registered assets) & 0.879 / 0.980 &  \\
\tblrowsep
Sellers: share of the top 10 by amount received & 61.6\% & 161 sellers with paid revenue; Gini 0.867 \\
\tblrowsep
Buyers: distinct payers / share with a single order & 604 / 39.7\% & Gini of payers 0.725; top 10 payers 37.3\% \\
\tblrowsep
Share of the official Ocean Market (orders / sales) & 79.0\% / 99.8\% & 15 marketplace addresses observed \\
\botrule
\end{tabular}
\end{table}

\subsection{Reward phases and the timing of paid volume}\label{app:C.2}

Paid volume was concentrated in the Beta phase of Data Farming and, within it, on the last day of each weekly round (Section~\ref{sec:4.1}). Table~\ref{tab:C2} divides the 2,315 purchases in mOCEAN for which the holder is identified by phase of Data Farming (Section~\ref{sec:3.1}). The Beta phase contains 99.9\% of the 41,994,706 mOCEAN paid (42.0 million); the 477 purchases outside it amount to 35,576 mOCEAN (0.085\%). Orders and free acquisitions, by contrast, continued in every phase.

Data Farming was an incentive program of the foundation that distributed OCEAN in weekly rounds, which run from Thursday to Wednesday (UTC). Holders of locked OCEAN allocated their stake to data assets on any supported network and received rewards according to the consume volume of those assets; in March 2023, the supported networks were Ethereum, Polygon, BNB Smart Chain, Energy Web Chain, and Moonriver, and rewards were paid on Ethereum \citep{oceanprotocol2023b,oceanprotocol2023c}.

In the Beta phase (rounds 9 to 28; October 27, 2022 to March 15, 2023), rewards were capped at consume volume times a multiplier, which the foundation lowered step by step so that by round 29 it would be ``no longer profitable to wash-consume'' \citep{oceanprotocol2023a}. From round 29, the first of the Main phase (March 16, 2023), the cap was 0.1\% of consume volume, the rate of the protocol fee \citep{oceanprotocol2023c}. Volume-based rewards ended in May 2024 \citep{oceanprotocol2024b}.

\begin{table}[!htbp]
\caption{Purchases and amount paid by phase of Data Farming.}\label{tab:C2}
\begin{tabular}{@{}L{0.360}R{0.160}R{0.160}R{0.160}R{0.160}@{}}
\toprule
Indicator & Before the Beta phase & Beta phase (rounds 9 to 28) & Main phase (from round 29) & All \\
\midrule
Purchases & 85 & 1,838 & 392 & 2,315 \\
\tblrowsep
Amount paid (mOCEAN) & 3,837 & 41,959,129 & 31,739 & 41,994,706 \\
\tblrowsep
Share of the amount paid & 0.009\% & 99.915\% & 0.076\% & 100\% \\
\tblrowsep
Median amount per purchase (mOCEAN) & 16.0 & 23,095 & 1.0 & 4,855 \\
\tblrowsep
Share of the amount that meets the strict criterion & 8.1\% & 50.3\% & 1.1\% & 50.2\% \\
\tblrowsep
Orders & 821 & 2,324 & 1,268 & 4,413 \\
\tblrowsep
Free acquisitions & 546 & 412 & 858 & 1,816 \\
\botrule
\end{tabular}
\footnotetext{Note: Purchases are those in mOCEAN for which the holder is identified. Orders and free acquisitions count all events in each phase.}
\end{table}

\begin{figure}[!htbp]
\centering
\includegraphics[width=1\linewidth]{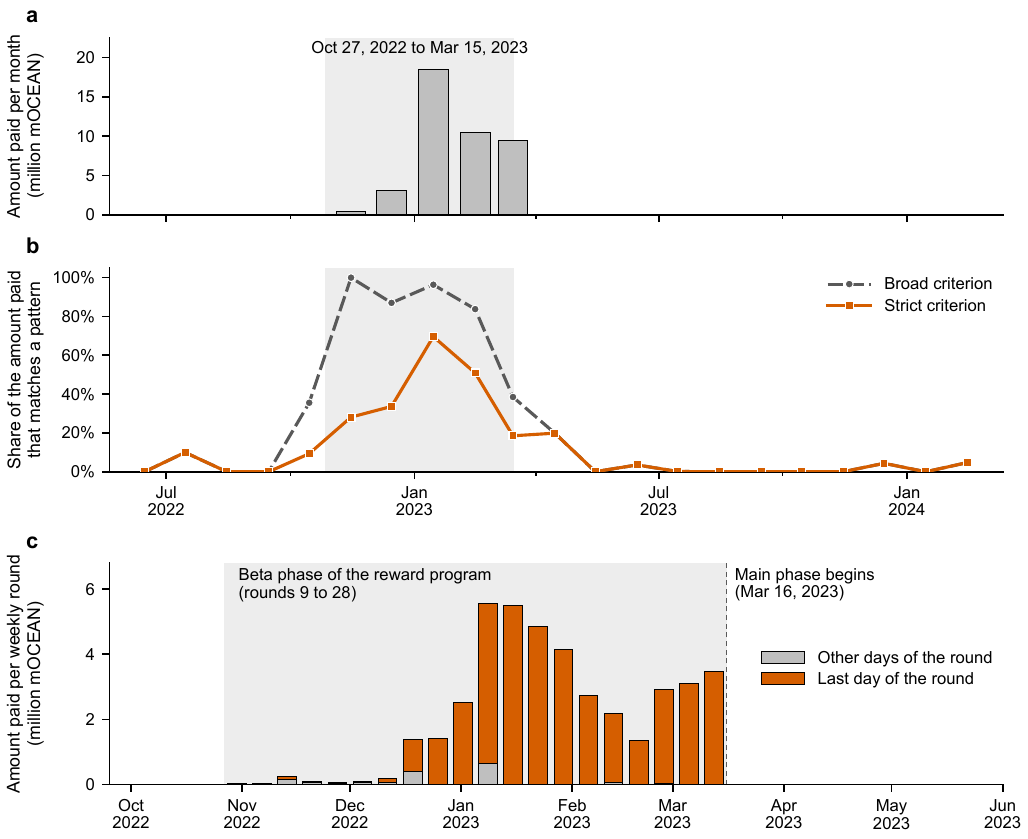}
\caption{Amount paid and the share that matches a wash-trading pattern. (a) Amount paid by month, (b) shares flagged under the strict and broad criteria by month, and (c) amount paid by weekly round of Data Farming, divided into the last day of the round (Wednesday, UTC) and the other days. The shaded band marks the Beta phase (rounds 9 to 28; October 27, 2022 to March 15, 2023), and the dashed line in (c) marks the start of the Main phase.}\label{fig:C1}
\end{figure}

Figure~\ref{fig:C1} shows the amount paid by month, the share of that amount that matches a wash-trading pattern, and the amount paid by weekly round. The share was high in the Beta phase, in which payments were concentrated: under the strict criterion it was about 70\% in January 2023, and under the broad criterion it exceeded 80\% from November 2022 to February 2023.

Within the Beta phase, 96.1\% of the amount paid, in 1,663 of the 1,838 purchases, fell on the last day of a round, 442 of them in its final hour; from round 17 (December 22, 2022) onward, the share was between 88\% and 100\% in every round (Fig.~\ref{fig:C1}c). The share was 97.4\% for the purchases that meet the strict criterion and 94.9\% for those that do not.

Paid volume ended with the phase: the last round of the Beta phase recorded 187 purchases totaling 3,474,035 mOCEAN (3.47 million), 180 of them on its last day (March 15, 2023), and the first round of the Main phase recorded one purchase of 15 mOCEAN.

\subsection{Types of orders, types of use, and marketplaces}\label{app:C.3}

The share of orders placed at acquisition is 86.0\% by the classification used in the main text and 88.7\% if the orders from smart contract wallets are counted (Section~\ref{sec:4.2}). Table~\ref{tab:4} of the main text classifies orders into four types by the function that was called. Orders placed together with a purchase (50.5\%) and together with a free acquisition (35.5\%) add up to 86.0\%; these acquire and order through a single function. The 121 orders (2.7\%) sent through smart contract wallets (ERC-4337) are a separate type by function, but all of them were accompanied by an acquisition event in the same transaction; counting them gives 88.7\%.

Computation and re-use were rare (Table~\ref{tab:C3}; Section~\ref{sec:4.2}). Of the 3,183 orders whose type of use could be determined, 2,917 (91.6\%) were downloads and 266 were Compute-to-Data; the assets for which metadata were obtained define 1,341 services, 69 of which are Compute-to-Data. The Compute-to-Data orders were limited to 30 assets and 12 payers, and a single payer placed 232 of them (87.2\%). The 203 re-uses were limited to 59 assets, and the median time from the original order to the re-use was about 42 minutes.

\begin{table}[!htbp]
\caption{Services defined and orders by type of service.}\label{tab:C3}
\fontsize{7bp}{8.5bp}\selectfont
\begin{tabular}{@{}L{0.140}R{0.110}R{0.090}R{0.110}R{0.090}R{0.100}R{0.180}R{0.180}@{}}
\toprule
Type of service & Services defined & Orders & Assets with an order & Payers & Orders re-used & First order & Last order \\
\midrule
Download & 1,272 & 2,917 & 681 & 546 & 2 & 2022-06-08 & 2026-04-23 \\
\tblrowsep
Compute-to-Data & 69 & 266 & 30 & 12 & 17 & 2023-03-08 & 2024-08-12 \\
\botrule
\end{tabular}
\footnotetext{Note: The table covers the 3,183 orders for which metadata were obtained and the service referred to by the order could be identified.}
\end{table}

The official Ocean Market accounts for 79.0\% of orders and 99.8\% of sales in mOCEAN (Table~\ref{tab:C4}; Section~\ref{sec:4.4}). An order records the address that receives the fee of the marketplace through which the asset was published, and Table~\ref{tab:C4} breaks down the 15 addresses observed. Among the others, 6 are smart contract addresses (11.4\% of orders) and 7 are addresses of market participants themselves (5.5\%), and 4.1\% of orders specify no marketplace. Orders through marketplaces other than the official one include almost no paid purchases.

\begin{table}[!htbp]
\caption{Orders by type of marketplace address.}\label{tab:C4}
\begin{tabular}{@{}L{0.300}R{0.130}R{0.100}R{0.140}R{0.130}R{0.200}@{}}
\toprule
Type of address & Addresses & Orders & Share of orders & Share of sales & Orders of the largest address \\
\midrule
Official Ocean Market & 1 & 3,487 & 79.0\% & 99.8\% & 3,487 \\
\tblrowsep
Smart contract addresses & 6 & 502 & 11.4\% & 0.0\% & 418 \\
\tblrowsep
Addresses of market participants & 7 & 243 & 5.5\% & 0.0\% & 195 \\
\tblrowsep
Not specified & 1 & 181 & 4.1\% & 0.0\% & 181 \\
\botrule
\end{tabular}
\end{table}

\subsection{Network structure and retention of participants}\label{app:C.4}

Paid trading took place inside separate groups, most trading pairs were new in every quarter, and more than half of the participants were active on a single day (Section~\ref{sec:4.3}). Table~\ref{tab:C5} shows structural indicators for the combined network, the paid network, and the free network. Over the whole period, the combined network had 670 participants, and its largest component contained 96.1\% of them. Modularity is computed with the Louvain method \citep{blondel2008}.

The eight connected components of the paid network have 142, 71, 23, 3, 3, 2, 2, and 2 participants; a component is a group whose members are linked by payments, directly or through others, and no payment links one component to another. Payments between different participants inside the two largest components account for 87.5\% of the amount paid in mOCEAN, and self-payments for the other 12.5\%; the 36 payments inside the third component were made in other tokens, and those inside the remaining five total 32 mOCEAN. Section~\ref{app:C.14} compares the two largest components.

\begin{table}[!htbp]
\caption{Structural indicators of the networks (combined, paid, and free).}\label{tab:C5}
\begin{tabular}{@{}L{0.323}L{0.226}L{0.226}L{0.226}@{}}
\toprule
Indicator & Combined network & Paid network & Free network \\
\midrule
Active nodes & 670 & 253 (248 in the structural indicators) & 449 (440) \\
\tblrowsep
Aggregated edges & 2,261 & 736 & 646 \\
\tblrowsep
Connected components / share of the largest component & 8 / 96.1\% & 8 / 57.3\% & 8 / 86.8\% \\
\tblrowsep
Density & 0.005 & 0.012 & 0.0033 \\
\tblrowsep
Modularity (Louvain) & 0.606 & 0.740 & 0.722 \\
\tblrowsep
Sellers or holders / buyers or recipients & --- & 161 / 161 & 98 / 427 (one-way distribution) \\
\tblrowsep
Concentration (Gini) & Share of the largest receiving node 6.4\% & Amount received 0.867 & Distributions 0.783; top 5 holders 50.8\% \\
\tblrowsep
Nodes active in both networks & --- & 73 (11.6\%) & --- \\
\tblrowsep
Self-payments & --- & 305 purchases, 12.5\% of the amount paid & --- \\
\botrule
\end{tabular}
\end{table}

\begin{figure}[!htbp]
\centering
\includegraphics[width=1\linewidth]{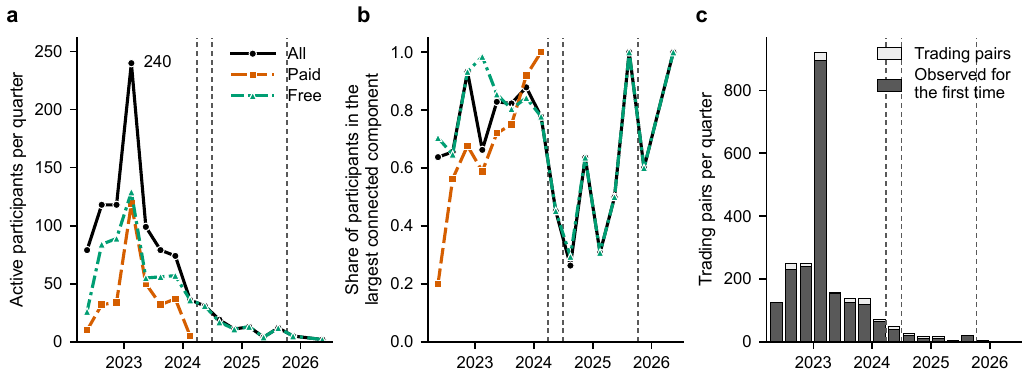}
\caption{Change in the network by quarter. (a) Active participants, (b) share of participants in the largest connected component, and (c) trading pairs and the pairs observed for the first time. All combines payments, free distribution, and orders; Paid covers payments only; Free covers free distribution only. Vertical dashed lines mark the three reference events named in Fig.~\ref{fig:2} of the main text.}\label{fig:C2}
\end{figure}

The change in the network is described by graphs built from the events of each quarter (Fig.~\ref{fig:C2}). The number of active participants was highest in the first quarter of 2023, at 240, and fell to 36, 31, 19, and 11 in the quarters of 2024; from the second quarter of 2024, paid transactions between different participants ceased, and only the free network remained. The share of trading pairs observed for the first time was at least 0.6 in every quarter and at least 0.86 until the end of 2023.

As for the duration of activity, 52.7\% of the 676 addresses that appear in payments, free distribution, or orders were active on a single day. Even among participants active on more than one day, the median time from first to last activity was 40.5 days. The 1,969 gaps between a participant's consecutive active days have a median of 7 days, and 33 of them (1.7\%) exceed 180 days, which is why participants are followed by half-year (Section~\ref{sec:3.3.4}).

Few participants in paid trading remained after the reward rule changed: of the 125 participants in paid trading during the Beta phase (116 buyers and 87 sellers), nine appear in any transaction from March 16, 2023 onward, eight of them in a paid purchase.

\subsection{Tracing of participants and use of the conversion contract}\label{app:C.5}

The token was converted mainly by holders of the token, not by participants in the data marketplace (Section~\ref{sec:4.4}). On the Ethereum mainnet, 5,520 addresses called the official contract that converts OCEAN to FET and converted about 271.5 million OCEAN, 69.7\% of it in the third quarter of 2024, when conversion began. Conversions from the same addresses as participants in the market on Polygon amount to 22 addresses and about 1.01 million OCEAN, only 0.4\% of the total, and the median time from the last activity of these addresses on Ocean to their conversion was 526 days.

We traced the 749 externally owned addresses that appear in the collected events in any role (holder, buyer, payer, consumer, free recipient, or transaction sender) along three paths (Section~\ref{sec:3.3.7}). First, we recovered the public key of each address from the signatures of its transactions, which was possible for 647 addresses, derived the corresponding account on the Fetch.ai chain, and checked whether that account had been used. Second, we checked whether each address had called the official contract that converts OCEAN to FET. Third, for addresses that had not converted, we checked their token balances and their withdrawals from Polygon. A migration that used a different key derivation path or passed through an exchange cannot be detected by these paths, and the absence of a record does not prove that a participant did not move.

Of the 749 addresses traced, 634 are participants in the trading network; the other 115 appear only in roles that do not form edges of the network, such as transaction sender or consumer. Conversely, 43 participants in the network are smart contracts and were not traced.

\subsection{Results without the purchases that match wash-trading patterns or fall in the Beta phase}\label{app:C.6}

To confirm that the results in Sections~\ref{sec:4.2} and~\ref{sec:4.3} do not stem from the purchases that match wash-trading patterns or from the reward period, we recomputed the main indicators without the 847 purchases that meet the strict criterion, without the 1,488 that meet the broad criterion, and without all purchases of the Beta phase of Data Farming (Table~\ref{tab:C6}). Indicators on orders and participants were computed without the orders placed in the same transaction as a removed purchase and without the payments made in that purchase.

The results on how datatokens were used hold. Without the purchases that meet the strict criterion, the share of orders placed at acquisition falls from 86.0\% to 82.7\%, and the median time from acquisition to order remains 26 seconds; without the purchases of the Beta phase, the values are 76.3\% and 24 seconds. Counted by the time of the order, 92.8\% of the 2,324 orders in the Beta phase and 78.4\% of the 2,089 orders outside it were placed at acquisition. The median realized price falls from 4,855 to 2,002 mOCEAN without the purchases that meet the strict criterion and is 1.0 mOCEAN outside the Beta phase.

The results on retention hold as well. Without the purchases that meet the strict criterion, 194 of the 200 participants who made paid transactions in 2023 (97.0\%) were not active from the second half of 2024 onward, and the paid network remains split into eight connected components, because the same participants made both flagged and unflagged purchases. Without the purchases of the Beta phase, retention is higher but still low: 85 of the 91 participants with paid transactions in 2023 (93.4\%) were not active from the second half of 2024 onward.

Of the 253 participants in the paid network, 125 traded in the Beta phase and 128 only outside it; 16 of the former (12.8\%) and 57 of the latter (44.5\%) were also active in the free network. The purchases of the Beta phase alone form three connected components, and those outside it form eight.

\begin{table}[!htbp]
\renewcommand{\tblrowsep}{\addlinespace[2pt]}
\caption{Main indicators without the purchases that match wash-trading patterns or fall in the Beta phase.}\label{tab:C6}
\begin{tabular}{@{}L{0.320}R{0.170}R{0.170}R{0.170}R{0.170}@{}}
\toprule
Indicator & All purchases & Without purchases that meet the strict criterion & Without purchases that meet the broad criterion & Without purchases of the Beta phase \\
\midrule
\multicolumn{5}{@{}l@{}}{\textit{Purchases and prices}} \\
\tblrowsep
Purchases & 2,372 & 1,525 & 884 & 534 \\
\tblrowsep
Amount paid (million mOCEAN) & 41.99 & 20.89 & 8.63 & 0.04 \\
\tblrowsep
Share of the amount paid in 2022-12 to 2023-03 & 98.8\% & 98.2\% & 99.6\% & 1.4\% \\
\tblrowsep
Assets with a paid purchase & 422 & 413 & 400 & 274 \\
\tblrowsep
Days from publication to the first paid purchase (median) & 5.1 & 5.2 & 5.4 & 2.7 \\
\tblrowsep
Share of assets with the first paid purchase within 30 days of publication & 97.9\% & 93.9\% & 93.0\% & 96.7\% \\
\tblrowsep
Median realized price (mOCEAN) & 4,855 & 2,002 & 2,002 & 1.0 \\
\tblrowsep
Minimum and maximum realized price (mOCEAN) & 1.0, 114,114 & 1.0, 114,114 & 1.0, 114,114 & 1.0, 500 \\
\tblrowsep
\multicolumn{5}{@{}l@{}}{\textit{Use of datatokens (Section~\ref{sec:4.2})}} \\
\tblrowsep
Orders & 4,413 & 3,571 & 2,949 & 2,610 \\
\tblrowsep
Share of orders placed at acquisition (types (i) and (ii)) & 86.0\% & 82.7\% & 79.0\% & 76.3\% \\
\tblrowsep
Median time from acquisition to order in seconds (number of orders) & 26 (230) & 26 (228) & 25 (210) & 24 (202) \\
\tblrowsep
\multicolumn{5}{@{}l@{}}{\textit{Participants (Section~\ref{sec:4.3})}} \\
\tblrowsep
Sellers, buyers & 161, 161 & 156, 145 & 154, 145 & 81, 53 \\
\tblrowsep
Participants in the paid network (of which with self-payments only) & 253 (5) & 248 (0) & 246 (0) & 143 (3) \\
\tblrowsep
Connected components of the paid network, share of the largest component & 8, 57.3\% & 8, 57.3\% & 9, 54.9\% & 8, 72.1\% \\
\tblrowsep
Participants with paid transactions in 2023 H1 who made them again in 2023 H2 & 16 of 162 (9.9\%) & 16 of 161 (9.9\%) & 16 of 157 (10.2\%) & 16 of 52 (30.8\%) \\
\tblrowsep
Participants with paid transactions in 2023 who were not active from 2024 H2 onward & 195 of 201 (97.0\%) & 194 of 200 (97.0\%) & 190 of 196 (96.9\%) & 85 of 91 (93.4\%) \\
\botrule
\end{tabular}
\footnotetext{Note: The realized price is based on the purchases in mOCEAN for which the holder is identified. The share of the largest component is relative to the participants other than those with self-payments only.}
\end{table}

\subsection{Content of the assets purchased in the Beta phase}\label{app:C.7}

The assets purchased while paid volume existed mostly describe crypto markets, public statistics, and the reward program itself (Sections~\ref{sec:4.1} and~\ref{sec:5.2}). We classified by content the 160 assets that had a purchase in mOCEAN in the Beta phase of Data Farming (Table~\ref{tab:C7}). Four types, defined below, received 94.0\% of the amount paid, and all 11 assets on the reward program belong to one seller.

The classification uses the name and the tags of each asset: names that refer to Data Farming or to the locking of OCEAN (data on the reward program and on Ocean itself); names that contain a trading pair or refer to a price history (prices, order books, and trades of crypto assets); names that refer to statistical series such as interest rates, bond issues, or census data (economic and social statistics); and the remaining assets tagged with defi, blockchain, cex, stablecoins, or crypto (statistics on crypto protocols, networks, and exchanges). It rests on names, tags, and descriptions; we did not inspect the files.

\begin{table}[!htbp]
\caption{Assets purchased in the Beta phase by type of content.}\label{tab:C7}
\begin{tabular}{@{}L{0.400}R{0.090}R{0.090}R{0.130}R{0.150}R{0.140}@{}}
\toprule
Type of content (examples) & Assets & Sellers & Purchases & Amount paid (million mOCEAN) & Share of the amount paid \\
\midrule
Prices, order books, and trades of crypto assets (ETH/USDT orderbook; Aggregated 1 hour BTC/USDT candles) & 58 & 9 & 645 & 11.02 & 26.3\% \\
\tblrowsep
Statistics on crypto protocols, networks, and exchanges (Crypto projects funding data; State of Stablecoins) & 50 & 47 & 483 & 11.12 & 26.5\% \\
\tblrowsep
Economic and social statistics (U.S. Gasoline Prices weekly update; Effective federal funds rate in the US over time) & 23 & 23 & 393 & 9.76 & 23.3\% \\
\tblrowsep
Data on the reward program and on Ocean itself (Data Farming Weekly Historical Volumes; Ve History) & 11 & 1 & 158 & 7.53 & 17.9\% \\
\tblrowsep
Other ([Clash of Clans] Object Detection tflite; 3D printing materials testing) & 18 & 10 & 159 & 2.54 & 6.0\% \\
\tblrowsep
All & 160 & 87 & 1,838 & 41.96 & 100.0\% \\
\botrule
\end{tabular}
\footnotetext{Note: The table covers the purchases in mOCEAN for which the holder is identified. Types are assigned in the order given in the text, and a seller can appear in more than one type.}
\end{table}

\subsection{Counts of participants}\label{app:C.8}

The number of participants differs between analyses because their scopes differ. Table~\ref{tab:C8} lists the counts used in the main text and in this appendix and relates them to one another. All counts are numbers of addresses; the synthetic nodes stand for the abandoned assets (Section~\ref{app:A.3}) and for the recipient of the protocol fee.

\begin{table}[!htbp]
\caption{Counts of participants and their scope.}\label{tab:C8}
\begin{tabular}{@{}L{0.100}L{0.310}L{0.370}L{0.220}@{}}
\toprule
Count & Who is counted & Relation to the other counts & Used in \\
\midrule
677 & Addresses that appear in at least one payment, marketplace fee, free distribution, or order & 634 externally owned addresses and 43 smart contracts & Fig.~\ref{fig:5}; Table~\ref{tab:6} \\
\tblrowsep
676 & The same without the one address that only received marketplace fees & 677 -- 1 & Section~\ref{app:C.4} (duration of activity) \\
\tblrowsep
670 & Nodes of the combined network & 677 -- 9 addresses with only self-directed records + 2 synthetic nodes & Table~\ref{tab:C5} \\
\tblrowsep
629 & Participants active in the paid or the free network & 253 + 449 -- 73 active in both; includes one synthetic node; 49 further addresses appear only in orders & Section~\ref{sec:4.3}; Fig.~\ref{fig:4} \\
\tblrowsep
253 & Participants in the paid network & 248 in connected components + 5 with self-payments only & Section~\ref{sec:4.3}; Fig.~\ref{fig:4}a \\
\tblrowsep
449 & Participants in the free network & 440 + 9 that distributed only to themselves; includes one synthetic node & Fig.~\ref{fig:4}b \\
\tblrowsep
749 & Externally owned addresses traced after the merger & 634 in the trading network + 115 that appear in other roles only & Sections~\ref{sec:3.3.7} and~\ref{sec:4.4}; Table~\ref{tab:6} \\
\tblrowsep
604 & Payers of orders & --- & Section~\ref{sec:4.4}; Table~\ref{tab:5} \\
\botrule
\end{tabular}
\end{table}

\subsection{Sensitivity of the wash-trading patterns to the thresholds}\label{app:C.9}

The shares of the amount paid that match the wash-trading patterns change little when the thresholds are varied (Section~\ref{sec:3.3.6}). The thresholds (Section~\ref{app:A.4}) are our own; Table~\ref{tab:C9} varies one threshold at a time and keeps the others at their baseline values. The share of the amount paid that meets the strict criterion stays between 47.3\% and 52.7\% (baseline 50.2\%), and the share that meets the broad criterion between 67.5\% and 82.7\% (baseline 79.5\%). Because the windows for three-party cycles are fixed from the start of observation, a longer window does not always flag more purchases. The concentration of the amount paid in the Beta phase (Section~\ref{app:C.2}) does not depend on these thresholds.

\begin{table}[!htbp]
\caption{Purchases and amount paid that match the wash-trading patterns under alternative thresholds.}\label{tab:C9}
\begin{tabular}{@{}L{0.360}R{0.160}R{0.160}R{0.160}R{0.160}@{}}
\toprule
Thresholds & Purchases that meet the strict criterion & Share of the amount paid (strict) & Purchases that meet the broad criterion & Share of the amount paid (broad) \\
\midrule
Baseline: round trip within 7 days, cycle within 30 days, 5 or more repeated purchases & 847 & 50.2\% & 1,488 & 79.5\% \\
\tblrowsep
Round trip within 1 day & 838 & 50.1\% & 1,482 & 79.4\% \\
\tblrowsep
Round trip within 3 days & 839 & 50.1\% & 1,483 & 79.4\% \\
\tblrowsep
Round trip within 14 days & 851 & 50.3\% & 1,490 & 79.5\% \\
\tblrowsep
Round trip within 30 days & 865 & 50.7\% & 1,503 & 79.8\% \\
\tblrowsep
Cycle within 7 days & 747 & 47.3\% & 1,411 & 77.4\% \\
\tblrowsep
Cycle within 14 days & 803 & 49.5\% & 1,454 & 79.2\% \\
\tblrowsep
Cycle within 60 days & 935 & 52.7\% & 1,570 & 81.7\% \\
\tblrowsep
Cycle within 90 days & 880 & 50.9\% & 1,521 & 80.1\% \\
\tblrowsep
3 or more repeated purchases & 847 & 50.2\% & 1,564 & 82.7\% \\
\tblrowsep
10 or more repeated purchases & 847 & 50.2\% & 1,391 & 69.6\% \\
\tblrowsep
20 or more repeated purchases & 847 & 50.2\% & 1,348 & 67.5\% \\
\botrule
\end{tabular}
\footnotetext{Note: The table covers the 2,315 purchases in mOCEAN for which the holder is identified. The strict criterion combines self-payments, round trips, and three-party cycles; the broad criterion adds repeated purchases of the same asset by the same buyer.}
\end{table}

\subsection{Supply of datatokens and the scope of unobserved transfers}\label{app:C.10}

The supply and balances read from the datatoken contracts show no resale by acquirers (Sections~\ref{sec:4.2} and~\ref{sec:5.8}). Transfers of datatokens between addresses were not collected (Section~\ref{sec:3.3.3}), but the total supply of each datatoken limits what such transfers could involve (Table~\ref{tab:C10}). The Enterprise contract burns an ordered datatoken, whereas the Standard contract passes it to the payment collector of the publisher, so that it remains in supply. Of the 2,312 datatokens, 2,113 (91.4\%) had a supply of zero, including 1,548 of the 1,553 Enterprise datatokens, on which 4,006 of the 4,188 acquisitions (95.7\%) took place. Datatokens that could have been resold outside the exchange are therefore largely confined to the Standard template: 182 acquisitions by 37 addresses for 106 datatokens.

To check whether acquired units were passed on, we read from the contracts, on November 28, 2026, the balances of all addresses that our records associate with the 199 datatokens with supply outstanding. In all 134 pairs of a Standard datatoken and an address that had acquired it, the balance was at least the units acquired minus the units sold back or ordered. No unit that had been acquired and left unordered had therefore left its acquirer, although a unit that left an address and later returned would not be detected.

The supply also indicates the origin of the datatokens used in the 267 standalone orders without an identified prior acquisition (Section~\ref{sec:4.2}). For 186 of these orders, no address had acquired the datatoken through the exchange or the dispenser, so that the units must have been issued directly by the publisher or by an address that the publisher had authorized to mint. For the other 81 orders, acquisitions of the datatoken exist, but none by the payer before the order.

\begin{table}[!htbp]
\caption{Supply of datatokens, acquisitions, and standalone orders by template.}\label{tab:C10}
\begin{tabular}{@{}L{0.460}R{0.180}R{0.180}R{0.180}@{}}
\toprule
Indicator & Enterprise & Standard & All \\
\midrule
Datatokens & 1,553 & 759 & 2,312 \\
\tblrowsep
Total supply of zero & 1,548 (99.7\%) & 565 (74.4\%) & 2,113 (91.4\%) \\
\tblrowsep
Supply outstanding: datatokens (units) & 5 (66) & 168 (1,417) & 173 (1,483) \\
\tblrowsep
Minted to the maximum supply & 0 & 26 & 26 \\
\tblrowsep
Acquisitions (share of all acquisitions) & 4,006 (95.7\%) & 182 (4.3\%) & 4,188 (100\%) \\
\tblrowsep
Acquisitions ordered in the same transaction & 3,916 & 0 & 3,916 \\
\tblrowsep
Orders & 4,077 & 336 & 4,413 \\
\tblrowsep
Standalone orders without a prior acquisition by the payer & 79 & 188 & 267 \\
\tblrowsep
Of these, datatoken never acquired through the exchange or the dispenser & 2 & 184 & 186 \\
\tblrowsep
Of these, datatoken acquired, but not by the payer before the order & 77 & 4 & 81 \\
\botrule
\end{tabular}
\footnotetext{Note: Total supply as read from each datatoken contract on July 5, 2026. Acquisitions are purchases from the exchange and free acquisitions from the dispenser. Units are whole datatokens; the 26 datatokens whose supply is at the largest value that the contract can record are not included in the units outstanding.}
\end{table}

\subsection{Channels of registration}\label{app:C.11}

The template followed the channel of registration (Table~\ref{tab:C11}; Section~\ref{sec:4.2}). Of the datatokens registered through the official marketplace, 92.9\% used Enterprise, as did all those registered through Acentrik, against 29.5\% of the others. The official marketplace accounts for 41.2\% of the datatokens but for 79.0\% of the orders and 91.9\% of the purchases.

The channels are identified from the creation events of the factory, which record the name of each data NFT and, for some, a link to the site through which it was created. Unlike the asset metadata, these records exist for every data NFT, so all 2,312 datatokens can be classified by the channel through which they were registered.

The first channel is the official marketplace, whose source code gives every data NFT the name Ocean Data NFT and applies one template, set in its configuration to Enterprise, to every asset that it publishes. The second is Acentrik, whose data NFTs carry its name or a link to its sites. The third comprises all other data NFTs, which carry names chosen by their creators and were registered through software libraries, scripts, or other front ends. Orders confirm the classification: 99.7\% of the orders for datatokens of the first channel name the official marketplace as the publishing marketplace.

The same records show what remains on the ledger when metadata are lost (Section~\ref{sec:4.4}). Of the 479 assets whose metadata could not be recovered (Section~\ref{app:B.2}), 404 (84.3\%) carry only default names: the name that the front end gives to every data NFT and a datatoken name that the front end generates at random. For these assets, nothing recorded on-chain describes the data.

\begin{table}[!htbp]
\caption{Datatokens, templates, and activity by channel of registration.}\label{tab:C11}
\begin{tabular}{@{}L{0.320}R{0.170}R{0.170}R{0.170}R{0.170}@{}}
\toprule
Indicator & Official marketplace & Acentrik & Other & All \\
\midrule
Datatokens & 952 (41.2\%) & 380 (16.4\%) & 980 (42.4\%) & 2,312 \\
\tblrowsep
Creators & 325 & 41 & 55 & 406 \\
\tblrowsep
Datatokens with the Enterprise template & 884 (92.9\%) & 380 (100\%) & 289 (29.5\%) & 1,553 (67.2\%) \\
\tblrowsep
Purchases & 2,180 (91.9\%) & 50 (2.1\%) & 142 (6.0\%) & 2,372 \\
\tblrowsep
Free acquisitions & 1,125 (61.9\%) & 454 (25.0\%) & 237 (13.1\%) & 1,816 \\
\tblrowsep
Orders & 3,488 (79.0\%) & 504 (11.4\%) & 421 (9.5\%) & 4,413 \\
\botrule
\end{tabular}
\footnotetext{Note: Channels are assigned from the name of the data NFT and the link recorded at its creation: the name Ocean Data NFT for the official marketplace, a name or link of Acentrik, and any other name. Creators are the addresses that owned the data NFTs at creation; 15 of them created data NFTs in two channels. Percentages are shares of all datatokens, purchases, free acquisitions, or orders; for the Enterprise template, they are shares of the datatokens of the channel.}
\end{table}

\subsection{Administration of the contracts}\label{app:C.12}

The owners and the administrative events of the contracts show two points for the decision-rights layer (Section~\ref{sec:4.4}). First, the parameters that the contracts leave open could be changed with a single signature, and in July 2022 the fee on every purchase was changed in this way within days. Second, this authority was not used after August 2, 2022. The cap on rewards in March 2023, the token merger, and the withdrawal took effect without any administrative event on these contracts; these decisions were taken outside them.

The contracts of the base layer reserve some functions for their owners. For the Router, the factory, the fee collector, and the reward contract on Polygon, we read the owners on November 28, 2026 and collected the administrative events emitted from the deployment of the Router on May 17, 2022 to that date (Table~\ref{tab:C12}).

The Router sets the protocol fees, lists the tokens to which the lower fee applies, and approves the exchange and dispenser contracts that datatokens can use. It is owned by a multisignature wallet with two signers, either of whom can execute a transaction alone. The same wallet owns the fee collector, which receives the protocol fees, and the contract that distributed rewards on Polygon. The factory, which adds, deactivates, and reactivates the templates of data NFTs and datatokens, is owned by the externally owned address that deployed the Router and the factory.

The four contracts emitted 19 administrative events, all between May 17 and August 2, 2022, 17 of them from the Router and the factory: eleven during the deployment on May 17, four in May and June, and four that changed the protocol fees between July 9 and August 2. In the 1,578 days from August 2, 2022 to the reading, no administrative event was recorded. The deactivation of a template and a change in the destination of the collected fees emit no event and would not appear in this record.

\begin{table}[!htbp]
\caption{Owners and administrative events of the contracts on Polygon.}\label{tab:C12}
\begin{tabular}{@{}L{0.150}L{0.370}L{0.220}L{0.260}@{}}
\toprule
Contract & Functions reserved for the owner & Owner & Administrative events \\
\midrule
Router & Protocol fees; tokens with the lower fee; approved exchange, dispenser, and pool contracts; factory; fee collector; transfer of ownership & Multisignature wallet (two signers, one required) & 13 (May 17 to August 2, 2022): 7 at deployment, 2 later additions, 4 changes of fees \\
\tblrowsep
Factory & Addition, deactivation, and reactivation of the templates of data NFTs and datatokens & Externally owned address (deployer) & 4 (May 17, 2022): 1 at deployment, 3 templates added \\
\tblrowsep
Fee collector & Destination of the collected fees & Same multisignature wallet & None (a change emits no event) \\
\tblrowsep
Reward contract & Withdrawal of tokens not yet allocated; list of strategy contracts & Same multisignature wallet & 2 (June 23, 2022): deployment and transfer to the wallet \\
\botrule
\end{tabular}
\footnotetext{Note: Owners as read from the contracts on November 28, 2026 (block 98,095,171). Events are those emitted from block 28,443,969 (May 17, 2022) to that date. For the reward contract, only transfers of ownership were collected. Dates are in UTC.}
\end{table}

The changes of the protocol fees show how this authority was used. The Router was deployed with a fee of 0.1\% for the listed tokens, which include mOCEAN, and 0.2\% for other tokens. On July 9, 2022, the fee was raised to 15\% for all tokens and, on July 11, to 100\%; the foundation reported that it did so to make unprofitable, and then to stop, an attack that drained the liquidity pools then offered by the protocol \citep{oceanprotocol2022}. On July 12, the fee was set to 90\% for the listed tokens, and on August 2, it returned to 0.1\%, where it has remained. Eleven purchases in mOCEAN were made at 90\%; the other 2,304 paid 0.1\%.

\subsection{Rewards distributed and their recipients}\label{app:C.13}

For the 20 rounds of the Beta phase, the rewards distributed across all networks were 13.1 times the protocol fees paid on the purchases on Polygon (Table~\ref{tab:C13}; Section~\ref{sec:4.1}). In these rounds, 549,309 OCEAN was distributed to 373 addresses, between 9,336 and 37,192 OCEAN per round, and the purchases on Polygon paid 41,917 mOCEAN in protocol fees; the rewards were thus 1.31\% of the amount paid. For round 28, the last of the phase, 35,123 OCEAN was distributed; for round 29, from which rewards were capped at 0.1\% of consume volume, 0.5 OCEAN. The larger distributions that resumed from round 48 derive from other networks or reward programs, and we do not analyze them. On May 3, 2024, when volume-based rewards ended \citep{oceanprotocol2024b}, 32.2 million OCEAN was distributed to 630 addresses.

The rewards of Data Farming were distributed on Ethereum (Section~\ref{sec:3.1}), where two contracts record them. In the first, holders of locked OCEAN allocated shares of their stake to data assets on any supported network. In the second, the amount that each address could claim was recorded for each weekly round and later claimed. We collected all events of both contracts from the deployment of the Ocean contracts on Ethereum to November 28, 2026. The contracts recorded 13,970 allocations by 585 addresses between September 26, 2022 and April 20, 2024. Of the 7,909 allocations made during the Beta phase, 96.6\% pointed to assets on Polygon. The rewards themselves cover assets on all networks and cannot be divided by network; on Ethereum, two purchases were recorded during the Beta phase, against 1,838 on Polygon.

\begin{table}[!htbp]
\caption{Rewards distributed on Ethereum and purchases on Polygon by period.}\label{tab:C13}
\begin{tabular}{@{}L{0.310}R{0.120}R{0.140}R{0.130}R{0.170}R{0.130}@{}}
\toprule
Period & Rounds with a distribution & Rewards (OCEAN) & Recipients & Amount paid on Polygon (mOCEAN) & Rewards per unit of protocol fee \\
\midrule
Rounds 5 to 8 (September 29 to October 26, 2022) & 4 & 20,000 & 114 & 3,665 & 5,463 \\
\tblrowsep
Rounds 9 to 28, Beta phase (October 27, 2022 to March 15, 2023) & 20 & 549,309 & 373 & 41,959,129 & 13.1 \\
\tblrowsep
Rounds 29 to 47 (March 16 to July 26, 2023) & 18 & 26.7 & 92 & 14,385 & 1.9 \\
\tblrowsep
Rounds 48 to 82 (July 27, 2023 to March 27, 2024) & 35 & 516,513 & 237 & 17,354 & --- \\
\tblrowsep
Final distribution (May 3, 2024) & 1 & 32,197,779 & 630 & --- & --- \\
\botrule
\end{tabular}
\footnotetext{Note: A distribution is assigned to the round that ended before it. Rewards are the amounts in OCEAN recorded as claimable on Ethereum; they cover assets on all networks. The amount paid is that of the purchases in mOCEAN on Polygon in the same rounds, of which the protocol fee is 0.1\%. The ratio is not shown from round 48, from which the distributions no longer derive from purchases on Polygon. Recipients are counted by address.}
\end{table}

Rewards went to the addresses that had allocated locked OCEAN, and they were concentrated: the largest recipient received 23.0\%, and the ten largest 69.7\%. Matched by address, 14 recipients were sellers or buyers in the purchases of the Beta phase (8 of the 87 sellers and 9 of the 116 buyers), and they received 38.0\% of the rewards. Any address that held locked OCEAN could collect rewards, so a participant who traded from one address and allocated from another cannot be matched; these shares are therefore lower bounds on the rewards that reached those who traded.

The allocations link purchases to rewards at the level of assets. Of the 1,838 purchases of the Beta phase, 1,815, with 99.997\% of the amount paid, were for an asset on which at least one address had an allocation in force at the time of the purchase. In the Beta phase, the purchases that meet the strict criterion account for 50.3\% of the amount paid, and purchases that do not meet it but in which the seller or the buyer received rewards account for a further 25.7\%; the remaining 24.0\% (801 purchases) neither match a pattern nor involve a recipient. Receiving rewards does not show that a purchase was made to earn them, because a publisher may allocate to its own asset and sell it to others. Section~\ref{app:C.14} examines the two groups of participants behind these figures.

\subsection{The two large groups of the paid network}\label{app:C.14}

The two groups in which almost all of the amount paid moved show two ways in which volume arose under the reward rule: a ring of many addresses that sold to and bought from one another, which the strict criterion captures, and repeated one-way purchases among a few large buyers and sellers, which it does not (Sections~\ref{sec:4.1} and~\ref{sec:4.3}). The groups are the two largest connected components of the paid network (Section~\ref{app:C.4}), to which we refer by their size as the group of 142 participants and the group of 71 participants. No payment, free distribution, or order links a member of one group to a member of the other. Table~\ref{tab:C14} compares them. A participant is an address, so that the table describes addresses, not actors (Section~\ref{sec:3.3.6}).

\begin{table}[!htbp]
\renewcommand{\tblrowsep}{\addlinespace[1.5pt]}
\caption{Purchases, timing, and relation to rewards in the two large groups of the paid network.}\label{tab:C14}
\begin{tabular}{@{}L{0.540}L{0.230}L{0.230}@{}}
\toprule
Indicator & Group of 142 participants & Group of 71 participants \\
\midrule
\multicolumn{3}{@{}l@{}}{\textit{Scale and period}} \\
\tblrowsep
Purchases between different participants & 1,162 & 842 \\
\tblrowsep
Amount paid (mOCEAN) and share of all purchases & 17,110,764 (40.7\%) & 19,651,345 (46.8\%) \\
\tblrowsep
First and last purchase & June 13, 2022 to February 13, 2024 & December 22, 2022 to March 15, 2023 \\
\tblrowsep
Share of the amount in the Beta phase & 99.8\% & 100\% \\
\tblrowsep
Sellers / buyers / both & 82 / 74 / 14 & 70 / 71 / 70 \\
\tblrowsep
Pairs of buyer and seller & 177 & 520 \\
\tblrowsep
Assets purchased & 305 & 74 \\
\tblrowsep
\multicolumn{3}{@{}l@{}}{\textit{Form and timing of purchases}} \\
\tblrowsep
Share of the amount in round trips or three-party cycles & 0.1\% & 80.7\% \\
\tblrowsep
Share of the amount in repeated purchases (5 or more) & 71.2\% & 12.3\% \\
\tblrowsep
Share of the amount on the last day of a round & 93.6\% & 99.7\% \\
\tblrowsep
Median purchase (mOCEAN) / distinct amounts & 2,002 / 157 & 30,030 / 15 \\
\tblrowsep
Beta phase: purchases of 10,000 mOCEAN or more; their buyers and sellers; their share of the amount & 495; 10 and 10; 97.3\% & 523; 61 and 60; 97.0\% \\
\tblrowsep
Beta phase: share of the amount paid by the largest buyer / the five largest buyers & 52.7\% / 95.4\% & 6.8\% / 31.6\% \\
\tblrowsep
Self-payments by members (mOCEAN) and share of all purchases & 4,006,612 (9.5\%) & 1,225,221 (2.9\%) \\
\tblrowsep
Purchases outside the Beta phase; amount (mOCEAN) & 321; 35,084 & 0; 0 \\
\tblrowsep
\multicolumn{3}{@{}l@{}}{\textit{Members over time}} \\
\tblrowsep
Largest number of members first active on one day & 16 (February 15, 2023) & 39 (February 22, 2023) \\
\tblrowsep
Members with any activity after March 15, 2023 & 86 & 0 \\
\tblrowsep
\multicolumn{3}{@{}l@{}}{\textit{Rewards and allocations}} \\
\tblrowsep
Members that received rewards for the Beta phase (share of these rewards) & 22 (38.3\%) & 0 \\
\tblrowsep
Beta phase: share of the amount for which the seller had allocated to the asset sold & 59.7\% & 0\% \\
\tblrowsep
Beta phase: share of the amount for which the seller or the buyer received rewards & 63.1\% & 0\% \\
\tblrowsep
Addresses that allocated to the assets purchased & 340 & 177 \\
\botrule
\end{tabular}
\footnotetext{Note: Amounts are those of the purchases in mOCEAN between different members of a group, and shares of all purchases refer to the 41,994,706 mOCEAN paid in the 2,315 purchases for which the holder is identified. Round trips, three-party cycles, and repeated purchases are the patterns of Section~\ref{sec:3.3.6}. The last day of a round is a Wednesday (UTC). Rewards are those distributed for rounds 9 to 28, and an allocation counts when it was in force at the time of the purchase (Section~\ref{app:C.13}). Activity covers payments, free distribution, and orders.}
\end{table}

The group of 71 accounts for almost all of the amount that meets the strict criterion apart from self-payments. Of the 50.2\% of the amount paid that meets the criterion (Table~\ref{tab:3} of the main text), self-payments are 12.5\%, purchases inside the group of 71 are 37.8\%, and purchases inside the group of 142 are 0.03\%.

The group of 71 traded only in the last 12 rounds of the Beta phase. Its 842 purchases fall on 15 days, all but four of them on the last day of a round, and take only 15 distinct amounts, each a round price plus the protocol fee of 0.1\% (for example, 2,002, 30,030, and 45,045 mOCEAN). Seventy of its 71 members both sold and bought. The number of members active in a round rose from 5 in round 17 to 70 in round 28, and 39 members appear for the first time on February 22, 2023. All 74 assets that they purchased were created between December 5, 2022 and February 17, 2023.

No member appears in a payment, a free distribution, or an order after March 15, 2023. None of these addresses received rewards or made an allocation; the 177 addresses that allocated to the assets of this group are other addresses, 139 of which also allocated to assets of the group of 142.

The group of 142 shows almost no round trips or cycles, but its volume depended on the reward program as well. In the Beta phase, which contains 99.8\% of its amount, the 495 purchases of 10,000 mOCEAN or more make up 97.3\% of the amount, and they passed between 10 buyers and 10 sellers. The largest buyer paid 52.7\% of the amount, and each of the next four bought from a single seller. Repeated purchases of the same asset by the same buyer, up to 86 times, account for 71.2\% of the amount of the group, and 93.6\% of it was paid on the last day of a round.

For 59.7\% of the amount in the Beta phase, the seller had allocated its own stake to the asset sold, so that it earned rewards on the consume volume of its own sales; 22 members received 38.3\% of the rewards of the Beta phase. Outside the Beta phase, the group made 321 purchases for 35,084 mOCEAN among 39 buyers and 74 sellers.

The patterns are defined by form and cannot detect a trade that one actor makes between two of its addresses (Section~\ref{sec:3.3.6}), so the absence of a pattern in the group of 142 is not evidence of real demand. Conversely, we cannot identify the actors behind the addresses or their intent, and allocating stake to an asset in order to earn rewards is what the program was designed for. We therefore do not count the purchases of the group of 142 as wash trading; they remain part of the upper bound on revenue based on real demand (Section~\ref{sec:4.1}).

\end{appendices}

\clearpage   


\begin{thebibliography}{}

\bibitem[Abbas \BOthers{.}(\APACyear{2021})]{abbas2021}
Abbas, A.E., Agahari, W., van~de Ven, M., Zuiderwijk, A., de Reuver, M. (2021). Business data sharing through data marketplaces: A systematic literature review. \textit{Journal of Theoretical and Applied Electronic Commerce Research}, \textit{16}(7), 3321--3339, \url{https://doi.org/10.3390/jtaer16070180}

\bibitem[Agahari \BOthers{.}(\APACyear{2022})]{agahari2022}
Agahari, W., Ofe, H., de Reuver, M. (2022). It is not (only) about privacy: How multi-party computation redefines control, trust, and risk in data sharing. \textit{Electronic Markets}, \textit{32}, 1577--1602, \url{https://doi.org/10.1007/s12525-022-00572-w}

\bibitem[Alt(\APACyear{2020a})]{alt2020a}
Alt, R. (2020a). Evolution and perspectives of electronic markets. \textit{Electronic Markets}, \textit{30}(1), 1--13, \url{https://doi.org/10.1007/s12525-020-00413-8}

\bibitem[Alt(\APACyear{2020b})]{alt2020b}
Alt, R. (2020b). Electronic Markets on blockchain markets. \textit{Electronic Markets}, \textit{30}(2), 181--188, \url{https://doi.org/10.1007/s12525-020-00428-1}

\bibitem[Ammann \BBA{} Hess(\APACyear{2025})]{ammann2025}
Ammann, J., \& Hess, T. (2025). To sell, to donate, or to barter? Value creation and capture through business model types in decentralized data ecosystems. \textit{Electronic Markets}, \textit{35}(1), 36, \url{https://doi.org/10.1007/s12525-025-00775-x}

\bibitem[Azcoitia \BOthers{.}(\APACyear{2023})]{azcoitia2023}
Azcoitia, S.A., Iordanou, C., Laoutaris, N. (2023). Understanding the price of data in commercial data marketplaces. \textit{2023 IEEE 39th International Conference on Data Engineering (ICDE)} (pp.\ 3718--3728). IEEE. \url{https://doi.org/10.1109/ICDE55515.2023.00300}

\bibitem[Azcoitia \BBA{} Laoutaris(\APACyear{2022})]{azcoitia2022}
Azcoitia, S.A., \& Laoutaris, N. (2022). A survey of data marketplaces and their business models. \textit{ACM SIGMOD Record}, \textit{51}(3), 18--29, \url{https://doi.org/10.1145/3572751.3572755}

\bibitem[Bendig \BBA{} Charlet(\APACyear{2025})]{bendig2025}
Bendig, D., \& Charlet, M. (2025). Opportunities and challenges of blockchain for multi-sided platforms. \textit{Electronic Markets}, \textit{35}(1), 25, \url{https://doi.org/10.1007/s12525-025-00765-z}

\bibitem[Bergemann \BBA{} Bonatti(\APACyear{2019})]{bergemann2019}
Bergemann, D., \& Bonatti, A. (2019). Markets for information: An introduction. \textit{Annual Review of Economics}, \textit{11}, 85--107, \url{https://doi.org/10.1146/annurev-economics-080315-015439}

\bibitem[Bergman \BOthers{.}(\APACyear{2022})]{bergman2022}
Bergman, R., Abbas, A.E., Jung, S., Werker, C., de Reuver, M. (2022). Business model archetypes for data marketplaces in the automotive industry. \textit{Electronic Markets}, \textit{32}(2), 747--765, \url{https://doi.org/10.1007/s12525-022-00547-x}

\bibitem[Blondel \BOthers{.}(\APACyear{2008})]{blondel2008}
Blondel, V.D., Guillaume, J.-L., Lambiotte, R., Lefebvre, E. (2008). Fast unfolding of communities in large networks. \textit{Journal of Statistical Mechanics: Theory and Experiment}, \textit{2008}(10), P10008, \url{https://doi.org/10.1088/1742-5468/2008/10/P10008}

\bibitem[Catalini \BBA{} Gans(\APACyear{2020})]{catalini2020}
Catalini, C., \& Gans, J.S. (2020). Some simple economics of the blockchain. \textit{Communications of the ACM}, \textit{63}(7), 80--90, \url{https://doi.org/10.1145/3359552}

\bibitem[Chen \BOthers{.}(\APACyear{2024})]{chen2024}
Chen, S., Chen, J., Yu, J., Luo, X., Wang, Y. (2024). The dark side of NFTs: A large-scale empirical study of wash trading. \textit{Proceedings of the 15th Asia-Pacific Symposium on Internetware} (pp.\ 447--456). ACM. \url{https://doi.org/10.1145/3671016.3674808}

\bibitem[Christidis \BOthers{.}(\APACyear{2022})]{christidis2022}
Christidis, J., Karkazis, P.A., Papadopoulos, P., Leligou, H.C. (2022). Decentralized blockchain-based IoT data marketplaces. \textit{Journal of Sensor and Actuator Networks}, \textit{11}(3), 39, \url{https://doi.org/10.3390/jsan11030039}

\bibitem[Cong \BOthers{.}(\APACyear{2023})]{cong2023}
Cong, L.W., Li, X., Tang, K., Yang, Y. (2023). Crypto wash trading. \textit{Management Science}, \textit{69}(11), 6427--6454, \url{https://doi.org/10.1287/mnsc.2021.02709}

\bibitem[European Parliament \& Council of the European Union(\APACyear{2022})]{eudga2022}
European Parliament \& Council of the European Union (2022). Regulation (EU) 2022/868 of the European Parliament and of the Council of 30 May 2022 on European data governance and amending Regulation (EU) 2018/1724 (Data Governance Act). \textit{Official Journal of the European Union}, \textit{L 152}, 1--44, \url{https://eur-lex.europa.eu/eli/reg/2022/868/oj}

\bibitem[Fassnacht \BOthers{.}(\APACyear{2023})]{fassnacht2023}
Fassnacht, M., Benz, C., Heinz, D., Leimstoll, J., Satzger, G. (2023). Barriers to data sharing among private sector organizations. \textit{Proceedings of the 56th Hawaii International Conference on System Sciences} (pp.\ 3695--3704). \url{https://doi.org/10.24251/HICSS.2023.453}

\bibitem[Feulner \BOthers{.}(\APACyear{2025})]{feulner2025}
Feulner, S., Guggenberger, T., Stoetzer, J.-C., Urbach, N. (2025). Beyond disintermediation: A multiple case study of emerging intermediary roles in blockchain applications. \textit{Electronic Markets}, \textit{35}(1), 98, \url{https://doi.org/10.1007/s12525-025-00832-5}

\bibitem[Franceschet(\APACyear{2023})]{franceschet2023}
Franceschet, M. (2023). Decentraland: The alleged decentralization of blockchain applications. \textit{Communications of the ACM}, \textit{66}(6), 45--47, \url{https://doi.org/10.1145/3563942}

\bibitem[Ghazawneh \BBA{} Henfridsson(\APACyear{2013})]{ghazawneh2013}
Ghazawneh, A., \& Henfridsson, O. (2013). Balancing platform control and external contribution in third-party development: The boundary resources model. \textit{Information Systems Journal}, \textit{23}(2), 173--192, \url{https://doi.org/10.1111/j.1365-2575.2012.00406.x}

\bibitem[Hein \BOthers{.}(\APACyear{2020})]{hein2020}
Hein, A., Schreieck, M., Riasanow, T., Soto~Setzke, D., Wiesche, M., B{\"o}hm, M., Krcmar, H. (2020). Digital platform ecosystems. \textit{Electronic Markets}, \textit{30}(1), 87--98, \url{https://doi.org/10.1007/s12525-019-00377-4}

\bibitem[Jacobides \BOthers{.}(\APACyear{2018})]{jacobides2018}
Jacobides, M.G., Cennamo, C., Gawer, A. (2018). Towards a theory of ecosystems. \textit{Strategic Management Journal}, \textit{39}(8), 2255--2276, \url{https://doi.org/10.1002/smj.2904}

\bibitem[Kennedy \BOthers{.}(\APACyear{2022})]{kennedy2022}
Kennedy, J., Subramaniam, P., Galhotra, S., Castro~Fernandez, R. (2022). Revisiting online data markets in 2022: A seller and buyer perspective. \textit{ACM SIGMOD Record}, \textit{51}(3), 30--37, \url{https://doi.org/10.1145/3572751.3572757}

\bibitem[Kernstock \BOthers{.}(\APACyear{2025})]{kernstock2025}
Kernstock, P., Harms, C., Hein, A., Krcmar, H. (2025). Establishing and governing data ecosystems at the crossroads of centralization and decentralization. \textit{Electronic Markets}, \textit{35}(1), 71, \url{https://doi.org/10.1007/s12525-025-00810-x}

\bibitem[Kollmann \BOthers{.}(\APACyear{2020})]{kollmann2020}
Kollmann, T., Hensellek, S., de Cruppe, K., Sirges, A. (2020). Toward a renaissance of cooperatives fostered by Blockchain on electronic marketplaces: A theory-driven case study approach. \textit{Electronic Markets}, \textit{30}(2), 273--284, \url{https://doi.org/10.1007/s12525-019-00369-4}

\bibitem[Koutroumpis \BOthers{.}(\APACyear{2020})]{koutroumpis2020}
Koutroumpis, P., Leiponen, A., Thomas, L.D.W. (2020). Markets for data. \textit{Industrial and Corporate Change}, \textit{29}(3), 645--660, \url{https://doi.org/10.1093/icc/dtaa002}

\bibitem[Lage \BOthers{.}(\APACyear{2022})]{lage2022}
Lage, O., Saiz-Santos, M., Zarzuelo, J.M. (2022). Decentralized platform economy: Emerging blockchain-based decentralized platform business models. \textit{Electronic Markets}, \textit{32}(3), 1707--1723, \url{https://doi.org/10.1007/s12525-022-00586-4}

\bibitem[La~Morgia \BOthers{.}(\APACyear{2023})]{lamorgia2023}
La~Morgia, M., Mei, A., Mongardini, A.M., Nemmi, E.N. (2023). A game of NFTs: Characterizing NFT wash trading in the Ethereum blockchain. \textit{2023 IEEE 43rd International Conference on Distributed Computing Systems (ICDCS)} (pp.\ 13--24). IEEE. \url{https://doi.org/10.1109/ICDCS57875.2023.00018}

\bibitem[Madlberger \BOthers{.}(\APACyear{2025})]{madlberger2025}
Madlberger, M., Niu, R., Fan, Y. (2025). Blockchain and electronic commerce: Transforming networks, platforms, and value creation. \textit{Electronic Markets}, \textit{35}, 109, \url{https://doi.org/10.1007/s12525-025-00851-2}

\bibitem[Mafrur(\APACyear{2025})]{mafrur2025}
Mafrur, R. (2025). AI-based crypto tokens: The illusion of decentralized AI? \textit{IET Blockchain}, \textit{5}(1), e70015, \url{https://doi.org/10.1049/blc2.70015}

\bibitem[McConaghy(\APACyear{2022})]{mcconaghy2022}
McConaghy, T. (2022). Ocean Protocol: Tools for the Web3 data economy. \textit{Handbook on Blockchain} (pp.\ 505--539). Springer. \url{https://doi.org/10.1007/978-3-031-07535-3_16}

\bibitem[Meneguzzo \BOthers{.}(\APACyear{2023})]{meneguzzo2023}
Meneguzzo, S., Favenza, A., Gatteschi, V., Schifanella, C. (2023). Exploring the potential of energy data marketplaces: An approach based on the Ocean Protocol. \textit{2023 IEEE 47th Annual Computers, Software, and Applications Conference (COMPSAC)} (pp.\ 1488--1494). IEEE. \url{https://doi.org/10.1109/COMPSAC57700.2023.00229}

\bibitem[Meyer \BBA{} Rowan(\APACyear{1977})]{meyer1977}
Meyer, J.W., \& Rowan, B. (1977). Institutionalized organizations: Formal structure as myth and ceremony. \textit{American Journal of Sociology}, \textit{83}(2), 340--363, \url{https://doi.org/10.1086/226550}

\bibitem[M{\"o}ller \BOthers{.}(\APACyear{2024})]{moller2024}
M{\"o}ller, F., Jussen, I., Springer, V., Gie{\ss}, A., Schweihoff, J.C., Gelhaar, J., \dots{} Otto, B. (2024). Industrial data ecosystems and data spaces. \textit{Electronic Markets}, \textit{34}, 41, \url{https://doi.org/10.1007/s12525-024-00724-0}

\bibitem[M{\"o}ller \BOthers{.}(\APACyear{2025})]{moller2025}
M{\"o}ller, F., Legner, C., Strobel, G., Schoormann, T., Cappiello, C., L{\'o}scio, B.F., Otto, B. (2025). Data ecosystems in IS research: The road so far, where we are now, and the road ahead. \textit{Electronic Markets}, \textit{35}, 111, \url{https://doi.org/10.1007/s12525-025-00860-1}

\bibitem[Nadini \BOthers{.}(\APACyear{2021})]{nadini2021}
Nadini, M., Alessandretti, L., Di~Giacinto, F., Martino, M., Aiello, L.M., Baronchelli, A. (2021). Mapping the NFT revolution: Market trends, trade networks, and visual features. \textit{Scientific Reports}, \textit{11}, 20902, \url{https://doi.org/10.1038/s41598-021-00053-8}

\bibitem[Nienstedt \BBA{} Trenz(\APACyear{2025})]{nienstedt2025}
Nienstedt, J., \& Trenz, M. (2025). From sharing to profiting: Exploring the interplay between value creation and strategic appropriation in data ecosystems. \textit{Electronic Markets}, \textit{35}, 91, \url{https://doi.org/10.1007/s12525-025-00823-6}

\bibitem[Ocean Protocol(\APACyear{2022})]{oceanprotocol2022}
Ocean Protocol (2022). \textit{Ocean Market changes: Analysis \& actions resulting from the liquidity draining attack on Ocean data pools.} Blog post. \url{https://blog.oceanprotocol.com/ocean-market-changes-3384fd7e113c}

\bibitem[Ocean Protocol(\APACyear{2023a})]{oceanprotocol2023a}
Ocean Protocol (2023a). \textit{Data Farming DF22 completed, DF23 started, reward function tuned.} Blog post. \url{https://blog.oceanprotocol.com/data-farming-df22-completed-df23-started-reward-function-tuned-ffd4359657ee}

\bibitem[Ocean Protocol(\APACyear{2023b})]{oceanprotocol2023b}
Ocean Protocol (2023b). \textit{Data Farming documentation.} \url{https://docs.oceanprotocol.com/data-farming}

\bibitem[Ocean Protocol(\APACyear{2023c})]{oceanprotocol2023c}
Ocean Protocol (2023c). \textit{DF30 completes and DF31 launches.} Blog post. \url{https://blog.oceanprotocol.com/df30-completes-and-df31-launches-ca0c789f477b}

\bibitem[Ocean Protocol(\APACyear{2024a})]{oceanprotocol2024a}
Ocean Protocol (2024a). \textit{Artificial Superintelligence Alliance unveil token with migration dApp tools now live.} Blog post. \url{https://blog.oceanprotocol.com/artificial-superintelligence-alliance-unveil-token-with-migration-dapp-tools-now-live-b66085a8a552}

\bibitem[Ocean Protocol(\APACyear{2024b})]{oceanprotocol2024b}
Ocean Protocol (2024b). \textit{Passive \& volume Data Farming airdrop has completed; they are now retired.} Blog post. \url{https://blog.oceanprotocol.com/passive-volume-data-farming-airdrop-has-completed-they-are-now-retired-6933520b5fcb}

\bibitem[Ocean Protocol(\APACyear{2025a})]{oceanprotocol2025a}
Ocean Protocol (2025a). \textit{Ocean Protocol documentation: Architecture, Provider, data NFTs and datatokens, Compute-to-Data.} \url{https://docs.oceanprotocol.com/}

\bibitem[Ocean Protocol(\APACyear{2025b})]{oceanprotocol2025b}
Ocean Protocol (2025b, October 9). \textit{Ocean Protocol Foundation withdraws from the Artificial Superintelligence Alliance.} Blog post. \url{https://blog.oceanprotocol.com/ocean-protocol-foundation-withdraws-from-the-artificial-superintelligence-alliance-4619c4604ea3}

\bibitem[Ovezik \BOthers{.}(\APACyear{2025})]{ovezik2025}
Ovezik, C., Karakostas, D., Milad, M., Woods, D.W., Kiayias, A. (2025). SoK: Measuring blockchain decentralization. \textit{Applied Cryptography and Network Security (ACNS 2025), LNCS 15825} (pp.\ 184--214). Springer. \url{https://doi.org/10.1007/978-3-031-95761-1_7}

\bibitem[Parker \BOthers{.}(\APACyear{2016})]{parker2016}
Parker, G.G., Van~Alstyne, M.W., Choudary, S.P. (2016). \textit{Platform revolution: How networked markets are transforming the economy and how to make them work for you}. W. W. Norton.

\bibitem[Polygon Labs(\APACyear{2022})]{polygonlabs2022}
Polygon Labs (2022, August 1). \textit{Acentrik, decentralized data marketplace now in enterprise release, is on Polygon mainnet.} Blog post. \url{https://polygon.technology/blog/acentrik-decentralized-data-marketplace-now-in-enterprise-release-is-on-polygon-mainnet}

\bibitem[Rochet \BBA{} Tirole(\APACyear{2003})]{rochet2003}
Rochet, J.-C., \& Tirole, J. (2003). Platform competition in two-sided markets. \textit{Journal of the European Economic Association}, \textit{1}(4), 990--1029, \url{https://doi.org/10.1162/154247603322493212}

\bibitem[Roth(\APACyear{2009})]{roth2009}
Roth, A.E. (2009). What have we learned from market design? J.~Lerner \& S.~Stern (Eds.), \textit{Innovation Policy and the Economy} (Vol.~9, pp.\ 79--112). University of Chicago Press. \url{https://doi.org/10.1086/592422}

\bibitem[Schomm \BOthers{.}(\APACyear{2013})]{schomm2013}
Schomm, F., Stahl, F., Vossen, G. (2013). Marketplaces for data: An initial survey. \textit{ACM SIGMOD Record}, \textit{42}(1), 15--26, \url{https://doi.org/10.1145/2481528.2481532}

\bibitem[Sockin \BBA{} Xiong(\APACyear{2023})]{sockin2023}
Sockin, M., \& Xiong, W. (2023). Decentralization through tokenization. \textit{The Journal of Finance}, \textit{78}(1), 247--299, \url{https://doi.org/10.1111/jofi.13192}

\bibitem[Spiekermann(\APACyear{2019})]{spiekermann2019}
Spiekermann, M. (2019). Data marketplaces: Trends and monetisation of data goods. \textit{Intereconomics}, \textit{54}(4), 208--216, \url{https://doi.org/10.1007/s10272-019-0826-z}

\bibitem[Srinivasan \BBA{} Lee(\APACyear{2017})]{srinivasan2017}
Srinivasan, B.S., \& Lee, L. (2017). \textit{Quantifying decentralization.} Medium (news.earn.com). \url{https://news.earn.com/quantifying-decentralization-e39db233c28e}

\bibitem[Stahl \BOthers{.}(\APACyear{2016})]{stahl2016}
Stahl, F., Schomm, F., Vossen, G., Vomfell, L. (2016). A classification framework for data marketplaces. \textit{Vietnam Journal of Computer Science}, \textit{3}, 137--143, \url{https://doi.org/10.1007/s40595-016-0064-2}

\bibitem[St{\"o}ger \BOthers{.}(\APACyear{2023})]{stoger2023}
St{\"o}ger, F., Zhou, A., Duan, H., Perrig, A. (2023). Demystifying Web3 centralization: The case of off-chain NFT hijacking. \textit{Financial Cryptography and Data Security (FC 2023), LNCS 13951} (pp.\ 182--199). Springer. \url{https://doi.org/10.1007/978-3-031-47751-5_11}

\bibitem[Tiwana(\APACyear{2014})]{tiwana2014}
Tiwana, A. (2014). \textit{Platform ecosystems: Aligning architecture, governance, and strategy}. Morgan Kaufmann.

\bibitem[T{\"o}nnissen \BOthers{.}(\APACyear{2020})]{tonnissen2020}
T{\"o}nnissen, S., Beinke, J.H., Teuteberg, F. (2020). Understanding token-based ecosystems: A taxonomy of blockchain-based business models of start-ups. \textit{Electronic Markets}, \textit{30}(2), 307--323, \url{https://doi.org/10.1007/s12525-020-00396-6}

\bibitem[Victor(\APACyear{2020})]{victor2020}
Victor, F. (2020). Address clustering heuristics for Ethereum. \textit{Financial Cryptography and Data Security (FC 2020), LNCS 12059} (pp.\ 617--633). Springer. \url{https://doi.org/10.1007/978-3-030-51280-4_33}

\bibitem[von Wachter \BOthers{.}(\APACyear{2023})]{vonwachter2023}
von Wachter, V., Jensen, J.R., Regner, F., Ross, O. (2023). NFT wash trading: Quantifying suspicious behaviour in NFT markets. \textit{Financial Cryptography and Data Security. FC 2022 International Workshops, LNCS 13412} (pp.\ 299--311). Springer. \url{https://doi.org/10.1007/978-3-031-32415-4_20}

\bibitem[Wang \BOthers{.}(\APACyear{2023})]{wang2023}
Wang, Z., Gao, J., Wei, X. (2023). Do NFTs' owners really possess their assets? A first look at the NFT-to-asset connection fragility. \textit{Proceedings of the ACM Web Conference 2023 (WWW '23)} (pp.\ 2099--2109). ACM. \url{https://doi.org/10.1145/3543507.3583281}

\bibitem[Yin(\APACyear{2018})]{yin2018}
Yin, R.K. (2018). \textit{Case study research and applications: Design and methods} (6th ed.). SAGE Publications.

\end{thebibliography}
\end{document}